%% file: main.tex
\documentclass[preprint,12pt]{elsarticle}

    \def\ManuscriptTitle{%
        Fluid-structure Interaction Analysis of Residual Intracranial Aneurysms
        After Clipping: Hemodynamic and Mechanical Effects of Clip Placement
    }

    \usepackage{local-colors}
    \usepackage{paper-style}
    \usepackage{stem-operators}

    \loadglsentries{glossary.tex}
    \loadglsentries{acronyms.tex}
    \loadglsentries{local-glossary.tex}

    \makeglossaries

    \usepackage[capitalise]{cleveref}

\begin{document}

    \import{tex/}{header.tex}

    \glsresetall

        \import{tex/}{introduction.tex}
        \import{tex/methodology/}{methodology-short.tex}
        \import{tex/results/}{results.tex}
        \import{tex/discussions/}{discussions.tex}

    \section{Acknowledgements}

    This work was supported by resources supplied by the National Laboratory of
    Scientific Computing through the use of the SDumont supercomputer (projet
    ID CFDIA). Funding: This research was supported by grant 2023/06609-9 of
    the \gls{fapesp}.

    \import{tex/}{supplementaryMaterial.tex}

    \bibliographystyle{etc/elsarticle-num-names}
    \bibliography{bib/clipping-wall-hemodynamics}

\end{document}

%% file: glossary.tex
%
%

\newglossaryentry{i}{
    type=hidden,
    name={\ensuremath{i}}
}
\newglossaryentry{j}{
    type=hidden,
    name={\ensuremath{j}}
}
\newglossaryentry{k}{
    type=hidden,
    name={\ensuremath{k}}
}
\newglossaryentry{p}{
    type=hidden,
    name={\ensuremath{p}}
}
\newglossaryentry{q}{
    type=hidden,
    name={\ensuremath{q}}
}

\newglossaryentry{radial}{
    type=hidden,
    name={\ensuremath{r}},
    description={Radial coordinate of the cylindric coordinate system}
}
\newglossaryentry{azimuthal}{
    type=hidden,
    name={\ensuremath{\theta}},
    description={Circunferential coordinate of the cylindric coordinate system}
}
\newglossaryentry{z}{
    type=hidden,
    name={\ensuremath{z}},
    description={Axial coordinate of the cylindric coordinate system}
}

\newglossaryentry{xAxis}{
    type=hidden,
    name={\ensuremath{x}},
    description={%
        First coordinate of the Cartesian system (normally, $x_1$)
    }
}
\newglossaryentry{yAxis}{
    type=hidden,
    name={\ensuremath{y}},
    description={%
        Second coordinate of the Cartesian system (normally, $x_2$)
    }
}
\newglossaryentry{zAxis}{
    type=hidden,
    name={\ensuremath{z}},
    description={%
        Third coordinate of the Cartesian system (normally, $x_3$)
    }
}
\newglossaryentry{xAxisUnitVector}{
    type=hidden,
    name={\ensuremath{\vec{i}}},
    description={%
    }
}
\newglossaryentry{yAxisUnitVector}{
    type=hidden,
    name={\ensuremath{\vec{j}}},
    description={%
    }
}
\newglossaryentry{zAxisUnitVector}{
    type=hidden,
    name={\ensuremath{\vec{k}}},
    description={%
    }
}

\newglossaryentry{genericUnitVector}{
    type=hidden,
    name={\ensuremath{\vec{e}}}
}
\newglossaryentry{metricTensor}{
    type=latin,
    name={\ensuremath{\tensor{g}}},
    description={Metric tensor of a curvilinear coordinate system}
}
\newglossaryentry{metricTensorComp}{
    type=hidden,
    name={\ensuremath{g}},
    description={Metric tensor of a curvilinear coordinate system}
}

\newglossaryentry{average}{
    type=subscript,
    name={\ensuremath{avg}},
    description={Indicates a time and surface averaged variable}
}
\newglossaryentry{maximum}{
    type=subscript,
    name={\ensuremath{max}},
    description={Indicates the maximum value of a sample}
}
\newglossaryentry{minimum}{
    type=subscript,
    name={\ensuremath{min}},
    description={Indicates the minimum value of a sample}
}
\newglossaryentry{percentil95}{
    type=subscript,
    name={\ensuremath{95}},
    description={Indicates the 95th percentile of a distribution}
}
\newglossaryentry{percentil99}{
    type=subscript,
    name={\ensuremath{99}},
    description={Indicates the 99th percentile of a distribution}
}
\newglossaryentry{solid}{
    type=superscript,
    name={\ensuremath{\mathrm{s}}},
    description={Used for solid-related variables}
}
\newglossaryentry{fluid}{
    type=superscript,
    name={\ensuremath{\mathrm{f}}},
    description={Used for fluid-related variables}
}
\newglossaryentry{fs}{
    type=superscript,
    name={\ensuremath{\mathrm{fs}}},
    description={Used for variables related to the fluid-solid interface}
}
\newglossaryentry{zeroTime}{
    type=subscript,
    name={\ensuremath{\mathrm{0}}},
    description={Indicates variables at the initial instant $t = 0$}
}
\newglossaryentry{timeIndex}{
    type=superscript,
    name={\ensuremath{\mathrm{n}}},
    description={Time index}
}
\newglossaryentry{fsiIteration}{
    type=subscript,
    name={\ensuremath{k}},
    description={%
        Index for a coupling iteration of the outer loop of the IQN-ILS
        algorithm
    }
}
\newglossaryentry{iteration}{
    type=hidden,
    name={\ensuremath{m}},
    description={%
        Index for iterations when solving a linear system  $\matrix{A}
        \cvec{x} = \cvec{b}$ with an iterative method
    }
}
\newglossaryentry{normal}{
    type=subscript,
    name={\ensuremath{n}},
    description={%
        Indicate the normal component of a vector to a surface, i.e.
        $\vec{u}_{n} = \vec{n}(\vec{n} \dprod \vec{u})$
    }
}
\newglossaryentry{tangential}{
    type=subscript,
    name={\ensuremath{t}},
    description={%
        Indicate the tangential component of a vector to a surface, i.e.
        $\vec{u}_{t} = (\tensor{I} - \vec{n}\vec{n}) \dprod \vec{u}$
    }
}
\newglossaryentry{boundary}{
    type=subscript,
    name={\ensuremath{b}},
    description={%
        Indicate a property on a boundary of a discretized domain in the
        context of the Finite Volume Method.
    }
}

\newglossaryentry{time}{
    type=latin,
    name={\ensuremath{t}},
    description={Time},
    unit={\si{\second}}
}
\newglossaryentry{positionVector}{
    type=latin,
    name={\ensuremath{\vec{r}}},
    description={Generic position vector},
    unit={\si{\meter}}
}
\newglossaryentry{temperature}{
    type=latin,
    name={\ensuremath{T}},
    description={Temperature},
    unit={\si{\kelvin}}
}
\newglossaryentry{deltat}{
    type=hidden,
    name={\ensuremath{\Delta \gls{time}}},
    description={Time-step},
    unit={\si{\second}}
}
\newglossaryentry{mass}{
    type=latin,
    name={\ensuremath{m}},
    description={Mass},
    unit={\si{\kilo\gram}}
}
\newglossaryentry{length}{
    type=latin,
    name={\ensuremath{L}},
    description={Length},
    unit={\si{\meter}}
}
\newglossaryentry{curveLength}{
    type=latin,
    name={\ensuremath{\vec{s}}},
    description={Vector length along a curve in space},
    unit={\si{\meter}}
}
\newglossaryentry{curve}{
    type=latin,
    name={\ensuremath{C}},
    description={%
        Representation of a curve in space
    },
    unit={-}
}
\newglossaryentry{perimeter}{
    type=latin,
    name={\ensuremath{P}},
    description={Perimeter of a contour},
    unit={\si{\meter}}
}
\newglossaryentry{surfaceArea}{
    type=latin,
    name={\ensuremath{A}},
    description={Area of a surface or region},
    unit={\si{\square\meter}}
}
\newglossaryentry{volume}{
    type=latin,
    name={\ensuremath{V}},
    description={Volume of a region in spatial coordinates},
    unit={\si{\cubic\meter}}
}
\newglossaryentry{surface}{
    type=latin,
    name={\ensuremath{S}},
    description={%
        Surface of volume \gls{volume}, $\partial V$, in spatial coordinates
    },
    unit={\si{\square\meter}}
}
\newglossaryentry{density}{
    type=greek,
    name={\ensuremath{\rho}},
    description={Density},
    unit={\si{\kilo\gram\per\cubic\meter}}
}
\newglossaryentry{force}{
    type=latin,
    name={\ensuremath{\vec{f}}},
    description={Generic force vector},
    unit={\si{\newton}}
}
\newglossaryentry{linearMomentum}{
    type=latin,
    name={\ensuremath{\vec{p}}},
    description={Linear momentum vector},
    unit={\si{\kilo\gram\meter\per\second}}
}
\newglossaryentry{torque}{
    type=latin,
    name={\ensuremath{\vec{T}}},
    description={Torque},
    unit={\si{\newton\meter}}
}
\newglossaryentry{angularMomentum}{
    type=latin,
    name={\ensuremath{\vec{H}}},
    description={Angular momentum vector},
    unit={\si{\kilo\gram\square\meter\per\second}}
}
\newglossaryentry{forceComp}{
    type=hidden,
    name={\ensuremath{f}},
    description={Component of the force vector},
    unit={\si{\newton}}
}
\newglossaryentry{traction}{
    type=latin,
    name={\ensuremath{\vec{t}}},
    description={Generic traction vector},
    unit={\si{\newton\per\square\meter}}
}
\newglossaryentry{tractionComp}{
    type=hidden,
    name={\ensuremath{t}},
    description={Generic traction vector},
    unit={\si{\newton\per\square\meter}}
}
\newglossaryentry{CauchyStress}{
    type=greek,
    name={\ensuremath{\tensor{\sigma}}},
    description={Cauchy stress tensor},
    unit={\si{\pascal}}
}
\newglossaryentry{CauchyStressComp}{
    type=hidden,
    name={\ensuremath{\sigma}},
    description={Cauchy stress tensor component},
    unit={\si{\pascal}}
}
\newglossaryentry{bodyForcesPerVolume}{
    type=latin,
    name={\ensuremath{\vec{f}_b}},
    description={Body forces per unit volume},
    unit={\si{\newton\per\cubic\meter}}
}
\newglossaryentry{bodyForcesPerMass}{
    type=latin,
    name={\ensuremath{\vec{b}}},
    description={Body forces per unit mass},
    unit={\si{\newton\per\kilo\gram}}
}
\newglossaryentry{bodyForcesPerMassComp}{
    type=hidden,
    name={\ensuremath{{b}}},
    description={Body forces per unit mass component},
    unit={\si{\newton\per\kilo\gram}}
}
\newglossaryentry{gravity}{
    type=latin,
    name={\ensuremath{\vec{g}}},
    description={Gravitational acceleration vector},
    unit={\si{\meter\per\square\second}}
}
\newglossaryentry{gravityComp}{
    type=hidden,
    name={\ensuremath{g}},
    description={Gravitational acceleration vector},
    unit={\si{\meter\per\square\second}}
}

%
%

\newglossaryentry{particle}{
    type=greek,
    name={\ensuremath{\xi}},
    description={Representation of a material particle},
    unit={\si{-}}
}
\newglossaryentry{EulerCoord}{
    type=latin,
    name={\ensuremath{\vec{x}}},
    description={Eulerian or spatial coordinates system (Cartesian coordinates)},
    unit={\si{\meter}}
}
\newglossaryentry{meshCoord}{
    type=greek,
    name={\ensuremath{\gvec{\chi}}},
    description={%
        Referential coordinates system for the arbitrary Lagrangian-Eulerian
        description
    },
    unit={\si{\meter}}
}
\newglossaryentry{LagrangeCoord}{
    type=greek,
    name={\ensuremath{\gvec{\xi}}},
    description={Lagrangian or material coordinates system},
    unit={\si{\meter}}
}
\newglossaryentry{meshCoordComp}{
    type=hidden,
    name={\ensuremath{\chi}},
    description={Referential, ALE or mesh coordinates system components},
    unit={\si{\meter}}
}
\newglossaryentry{EulerCoordComp}{
    type=hidden,
    name={\ensuremath{x}},
    description={Eulerian or spatial coordinates components},
    unit={\si{\meter}}
}
\newglossaryentry{LagrangeCoordComp}{
    type=hidden,
    name={\ensuremath{\xi}},
    description={Lagrangian or material coordinates components},
    unit={\si{\meter}}
}

\newglossaryentry{domain}{
    type=greek,
    name={\ensuremath{\Omega}},
    description={Spatial solution domain},
    unit={\si{\cubic\meter}}
}
\newglossaryentry{domainBoundary}{
    type=greek,
    name={\ensuremath{\Lambda}},
    description={Boundary of the domain \gls{domain}},
    unit={\si{\square\meter}}
}
\newglossaryentry{contour}{
    type=greek,
    name={\ensuremath{\Gamma}},
    description={%
        Generic three-dimensional contour; boundary of an open surface
        \gls{surface}, $\partial \gls{surface}$, in spatial coordinates
    },
    unit={\si{\meter}}
}
\newglossaryentry{nablaSpatial}{
    type=other,
    name={\ensuremath{\nabla}},
    description={Nabla operator in Eulerian coordinates},
    unit={\si{\per\meter}}
}
\newglossaryentry{nablaMaterial}{
    type=other,
    name={\ensuremath{\nabla_0}},
    description={Nabla operator in the initial material coordinates},
    unit={\si{\per\meter}}
}
\newglossaryentry{materialDomain}{
    type=greek,
    name={\ensuremath{\Omega_{\xi}}},
    description={Solution domain as seen by the material coordinates},
    unit={\si{\cubic\meter}}
}
\newglossaryentry{meshDomain}{
    type=greek,
    name={\ensuremath{\Omega_{\chi}}},
    description={Solution domain as seen by the reference coordinates},
    unit={\si{\cubic\meter}}
}
\newglossaryentry{materialVolume}{
    type=latin,
    name={\ensuremath{V_{\xi}}},
    description={Volume of an amount of particles in material coordinates},
    unit={\si{\cubic\meter}}
}
\newglossaryentry{meshVolume}{
    type=latin,
    name={\ensuremath{V_{\chi}}},
    description={Control volume in ALE coordinates},
    unit={\si{\cubic\meter}}
}
\newglossaryentry{sNormalVector}{
    type=latin,
    name={\ensuremath{\versor{n}}},
    description={%
        Unit normal vector to the surface \gls{surface} pointing outwards
    },
    unit={\si{-}}
}
\newglossaryentry{sNormalVectorComp}{
    type=hidden,
    name={\ensuremath{n}},
    unit={\si{-}}
}

\newglossaryentry{funcMaterial}{
    type=latin,
    name={\ensuremath{f_{\xi}}},
    description={Function $f$ representing any scalar variable of the material},
    unit={\si{-}}
}
\newglossaryentry{funcSpatial}{
    type=latin,
    name={\ensuremath{f}},
    description={%
        Spatial function $f$ representing any scalar variable of the material
    },
    unit={\si{-}}
}
\newglossaryentry{funcMesh}{
    type=latin,
    name={\ensuremath{f_{\chi}}},
    description={%
        ALE description of a function $f$ representing any scalar variable of
        the material
    },
    unit={\si{-}}
}
\newglossaryentry{materialSpatialMap}{
    type=greek,
    name={\ensuremath{\gvec{\Phi}}},
    description={Mapping of material coordinates onto spatial coordinates},
    unit={\si{-}}
}
\newglossaryentry{meshSpatialMap}{
    type=greek,
    name={\ensuremath{\gvec{\Psi}}},
    description={Mapping of mesh coordinates onto spatial coordinates},
    unit={\si{-}}
}
\newglossaryentry{materialMeshMap}{
    type=greek,
    name={\ensuremath{\gvec{\Xi}}},
    description={Mapping of material coordinates onto mesh coordinates},
    unit={\si{-}}
}
\newglossaryentry{identityTensor}{
    type=latin,
    name={\ensuremath{\tensor{I}}},
    description={Second order identity tensor},
    unit={\si{-}}
}
\newglossaryentry{KroneckerDeltaComp}{
    type=hidden,
    name={\ensuremath{\delta}},
    description={Kronecker's delta symbol},
    unit={\si{-}}
}
\newglossaryentry{kroneckerDelta}{
    type=hidden,
    name={\ensuremath{\gls{KroneckerDeltaComp}_{ij}}},
    description={Kronecker's delta},
    unit={\si{-}}
}
\newglossaryentry{cartesianVersor}{
    type=hidden,
    name={\ensuremath{\versor{e}}},
    description={%
        Generic cartesian versor
    }
}
\newglossaryentry{permutationTensor}{
    type=hidden,
    name={\ensuremath{\epsilon_{ijk}}},
    description={Permutation or Levi-Civita third-order tensor},
    unit={\si{-}}
}
\newglossaryentry{permutationTensorComp}{
    type=hidden,
    name={\ensuremath{\epsilon}},
    description={Permutation's tensor symbol},
    unit={\si{-}}
}
\newglossaryentry{fourthIdentityTensor}{
    type=latin,
    name={\ensuremath{\fourthTensor{I}}},
    description={Fourth-order identity tensor},
    unit={\si{-}}
}

\newglossaryentry{Jacobian}{
    type=latin,
    name={\ensuremath{J}},
    description={Jacobian (determinant of the deformation gradient)},
    unit={\si{-}}
}
\newglossaryentry{materialJacobianMatrix}{
    type=latin,
    name={\ensuremath{\mathbf{J}_{\gls{materialSpatialMap}}}},
    description={Jacobian matrix of the material-spatial mapping},
    unit={\si{-}}
}
\newglossaryentry{meshJacobianMatrix}{
    type=latin,
    name={\ensuremath{\mathbf{J}_{\gls{meshSpatialMap}}}},
    description={Jacobian matrix of the mesh-spatial mapping},
    unit={\si{-}}
}
\newglossaryentry{materialJacobian}{
    type=latin,
    name={\ensuremath{\mathrm{J}_{\gls{materialSpatialMap}}}},
    description={Jacobian of the material-spatial mapping},
    unit={\si{-}}
}
\newglossaryentry{meshJacobian}{
    type=latin,
    name={\ensuremath{\mathrm{J}_{\gls{meshSpatialMap}}}},
    description={Jacobian of the mesh-spatial mapping},
    unit={\si{-}}
}

\newglossaryentry{velocity}{
    type=latin,
    name={\ensuremath{\vec{v}}},
    description={Material velocity},
    unit={\si{\meter\per\second}}
}
\newglossaryentry{acceleration}{
    type=latin,
    name={\ensuremath{\vec{a}}},
    description={Material acceleration},
    unit={\si{\meter\per\square\second}}
}
\newglossaryentry{angularVelocity}{
    type=latin,
    name={\ensuremath{\gvec{\zeta}}},
    description={Angular velocity},
    unit={\si{\radian\per\second}}
}
\newglossaryentry{velocityComp}{
    type=hidden,
    name={\ensuremath{v}},
    description={Material velocity},
    unit={\si{\meter\per\second}}
}
\newglossaryentry{angularVelocityComp}{
    type=hidden,
    name={\ensuremath{\zeta}},
    unit={\si{\radian\per\second}}
}
\newglossaryentry{accelerationComp}{
    type=hidden,
    name={\ensuremath{a}},
    description={Material acceleration},
    unit={\si{\meter\per\square\second}}
}
\newglossaryentry{xVelocity}{
    type=latin,
    name={\ensuremath{v_x}},
    description={%
        Velocity component on the x direction of the spatial coordinates
    },
    unit={\si{\meter\per\second}}
}
\newglossaryentry{yVelocity}{
    type=latin,
    name={\ensuremath{v_y}},
    description={%
        Velocity component on the y direction of the spatial coordinates
    },
    unit={\si{\meter\per\second}}
}
\newglossaryentry{zVelocity}{
    type=latin,
    name={\ensuremath{v_z}},
    description={%
        Velocity component on the z direction of the spatial coordinates
    },
    unit={\si{\meter\per\second}}
}
\newglossaryentry{meshVelocity}{
    type=greek,
    name={\ensuremath{\gvec{\omega}}},
    description={Mesh velocity},
    unit={\si{\meter\per\second}}
}
\newglossaryentry{xMeshVelocity}{
    type=hidden,
    name={\ensuremath{\omega_x}},
    description={%
        Mesh velocity component on the x direction of the spatial coordinates
    },
    unit={\si{\meter\per\second}}
}
\newglossaryentry{yMeshVelocity}{
    type=hidden,
    name={\ensuremath{\omega_y}},
    description={%
        Mesh velocity component on the y direction of the spatial coordinates
    },
    unit={\si{\meter\per\second}}
}
\newglossaryentry{zMeshVelocity}{
    type=hidden,
    name={\ensuremath{\omega_z}},
    description={%
        Mesh velocity component on the z direction of the spatial coordinates
    },
    unit={\si{\meter\per\second}}
}
\newglossaryentry{meshVelocityNode}{
    type=greek,
    name={\ensuremath{\gvec{\omega}_{node}}},
    description={%
        Mesh velocity at the geometric nodes of the Finite Volume mesh
    },
    unit={\si{\meter\per\second}}
}
\newglossaryentry{materialMeshVelocity}{
    type=latin,
    name={\ensuremath{\hat{\vec{v}}}},
    description={%
        Material velocity measured from the ALE coordinates point of view
    },
    unit={\si{\meter\per\second}}
}
\newglossaryentry{convectiveVelocity}{
    type=latin,
    name={\ensuremath{\vec{c}}},
    description={Convective velocity},
    unit={\si{\meter\per\second}}
}

%
%

\newglossaryentry{numberDoF}{
    type=latin,
    name={\ensuremath{V}},
    description={Degrees of freedom of a heterogeneous thermodynamical system},
    unit={-}
}
\newglossaryentry{inlet}{
    type=subscript,
    name={\ensuremath{e}},
    description={Indicates inlet variables}
}
\newglossaryentry{outlet}{
    type=subscript,
    name={\ensuremath{s}},
    description={Indicates outlet variables}
}
\newglossaryentry{reversible}{
    type=superscript,
    name={\ensuremath{\mathrm{rev}}},
    description={Indicates a reversible process}
}
\newglossaryentry{irreversible}{
    type=superscript,
    name={\ensuremath{\mathrm{irrev}}},
    description={Indicates an irreversible process}
}
\newglossaryentry{saturated}{
    type=subscript,
    name={\ensuremath{\mathit{SAT}}},
    description={Indicates a saturated state}
}
\newglossaryentry{satLiquid}{
    type=subscript,
    name={\ensuremath{l}},
    description={Indicates the liquid-satured state}
}
\newglossaryentry{satVapor}{
    type=subscript,
    name={\ensuremath{v}},
    description={Indicates the vapor-satured state}
}
\newglossaryentry{satSolid}{
    type=subscript,
    name={\ensuremath{s}},
    description={Indicates the solid-satured state}
}
\newglossaryentry{compressedLiquid}{
    type=subscript,
    name={\ensuremath{\mathit{LC}}},
    description={Indicates compressed liquid states}
}
\newglossaryentry{critical}{
    type=subscript,
    name={\ensuremath{C}},
    description={Indicates the critical state}
}
\newglossaryentry{triple}{
    type=subscript,
    name={\ensuremath{triplo}},
    description={Indicates the triple point}
}
\newglossaryentry{reduced}{
    type=subscript,
    name={\ensuremath{r}},
    description={Indicates reduced thermodinamic properties}
}
\newglossaryentry{substance}{
    type=subscript,
    name={\ensuremath{i}},
    description={Indicates a substance}
}
\newglossaryentry{closedSystem}{
    type=subscript,
    name={\ensuremath{\textsc{s}}},
    description={Indicates a closed system quantity}
}
\newglossaryentry{controlVolume}{
    type=subscript,
    name={\ensuremath{\textsc{vc}}},
    description={Indicates a control-volume quantity}
}
\newglossaryentry{environmentState}{
    type=subscript,
    name={\ensuremath{0}},
    description={%
        Indicates a the state of the environment or surrounding of a
        system
    }
}
\newglossaryentry{hotReservoir}{
    type=subscript,
    name={\ensuremath{H}},
    description={Indicates the properties of a \enquote{hot} reservoir}
}
\newglossaryentry{coldReservoir}{
    type=subscript,
    name={\ensuremath{L}},
    description={Indicates the properties of a \enquote{cold} reservoir}
}
\newglossaryentry{cyclicMachine}{
    type=subscript,
    name={\ensuremath{M}},
    description={Indicates a cyclic thermal machine}
}
\newglossaryentry{refrigerator}{
    type=subscript,
    name={\ensuremath{R}},
    description={Indicates a refrigerator}
}
\newglossaryentry{heatPump}{
    type=subscript,
    name={\ensuremath{BC}},
    description={Indicates a heat pump}
}
\newglossaryentry{CarnotCycle}{
    type=subscript,
    name={\ensuremath{C}},
    description={Indicates a property of the cycle of Carnot}
}
\newglossaryentry{base}{
    type=hidden,
    name={\ensuremath{b}},
    description={Indicates a property at a reference arbitrary base}
}

\newglossaryentry{vaporQuality}{
    type=latin,
    name={\ensuremath{x}},
    description={%
        Vapor quality or vapor mass fraction of a saturated liquid-vapor mixture
    },
    unit={\si{\pascal}}
}
\newglossaryentry{gasConstant}{
    type=latin,
    name={\ensuremath{R}},
    description={%
        Constant of a specific gas
    },
    unit={\si{\kilo\joule\per\kilo\gram\per\kelvin}}
}
\newglossaryentry{universalGasConstant}{
    type=latin,
    name={\ensuremath{\molar{R}}},
    description={%
        Universal constant of gases
    },
    unit={\si{\kilo\joule\per\kilo\mol\per\kelvin}}
}
\newglossaryentry{compressibilityFactor}{
    type=latin,
    name={\ensuremath{Z}},
    description={Compressibiility factor},
    unit={-}
}
\newglossaryentry{PitzerAcentricFactor}{
    type=greek,
    name={\ensuremath{\omega}},
    description={Pitzer's acentric factor},
    unit={-}
}
\newglossaryentry{WuPolarFactor}{
    type=latin,
    name={\ensuremath{Y}},
    description={Wu-Stiel's polarity factor},
    unit={-}
}
\newglossaryentry{massFlowRate}{
    type=latin,
    name={\ensuremath{\dot{m}}},
    description={Mass flow rate},
    unit={\si{\kilo\gram\per\second}}
}

\newglossaryentry{speciesA}{
    type=hidden,
    name={\ensuremath{A}},
    description={Species A},
    unit={\si{-}}
}
\newglossaryentry{speciesB}{
    type=hidden,
    name={\ensuremath{B}},
    description={Species B},
    unit={\si{-}}
}
\newglossaryentry{numberMoles}{
    type=latin,
    name={\ensuremath{n}},
    description={Number of moles of a species $i$ in a system},
    unit={\si{\mol}}
}
\newglossaryentry{numberSpecies}{
    type=latin,
    name={\ensuremath{N}},
    description={Number of moles of a species $i$ in a system},
    unit={-}
}
\newglossaryentry{numberPhases}{
    type=latin,
    name={\ensuremath{p}},
    description={Number of phases in a heterogeneous mixture},
    unit={-}
}
\newglossaryentry{specificVolume}{
    type=latin,
    name={\ensuremath{v}},
    description={Specific volume -- volume per mass},
    unit={\si{\cubic\meter\per\kilogram}}
}
\newglossaryentry{modifiedReducedVolume}{
    type=hidden,
    name={\ensuremath{\gls{specificVolume}^{'}_{\gls{reduced}}}},
    description={Modified specific volume used for the reduced definition},
    unit={\si{-}}
}
\newglossaryentry{totalEnergy}{
    type=latin,
    name={\ensuremath{E}},
    description={Total energy of a system},
    unit={\si{\joule}}
}
\newglossaryentry{kineticEnergy}{
    type=latin,
    name={\ensuremath{E_c}},
    description={Kinetic energy of a system},
    unit={\si{\joule}}
}
\newglossaryentry{potentialEnergy}{
    type=latin,
    name={\ensuremath{E_p}},
    description={Potential energy of a system},
    unit={\si{\joule}}
}
\newglossaryentry{internalEnergy}{
    type=latin,
    name={\ensuremath{U}},
    description={Internal energy of a system},
    unit={\si{\joule}}
}
\newglossaryentry{intInternalEnergy}{
    type=latin,
    name={\ensuremath{u}},
    description={Intensive internal energy of a system},
    unit={\si{\joule\per\kilo\gram}}
}
\newglossaryentry{intTotalEnergy}{
    type=latin,
    name={\ensuremath{e}},
    description={Intensive total energy of a system},
    unit={\si{\joule\per\kilo\gram}}
}
\newglossaryentry{enthalpy}{
    type=latin,
    name={\ensuremath{H}},
    description={Enthalpy of a system},
    unit={\si{\joule}}
}
\newglossaryentry{intEnthalpy}{
    type=latin,
    name={\ensuremath{h}},
    description={Intensive enthalpy of a system},
    unit={\si{\joule\per\kilo\gram}}
}

\newglossaryentry{entropy}{
    type=latin,
    name={\ensuremath{S}},
    description={Entropy of a system},
    unit={\si{\joule\per\kelvin}}
}
\newglossaryentry{intEntropy}{
    type=latin,
    name={\ensuremath{s}},
    description={Intensive entropy of a system},
    unit={\si{\joule\per\kilo\gram\per\kelvin}}
}

\newglossaryentry{HelmholtzFreeEnergy}{
    type=latin,
    name={\ensuremath{A}},
    description={Helmholtz free-energy of a system},
    unit={\si{\joule}}
}
\newglossaryentry{intHelmholtzFreeEnergy}{
    type=latin,
    name={\ensuremath{a}},
    description={Intensive Helmholtz free-energy of a system},
    unit={\si{\joule\per\kilo\gram}}
}

\newglossaryentry{GibbsFreeEnergy}{
    type=latin,
    name={\ensuremath{G}},
    description={Gibbs free-energy of a system},
    unit={\si{\joule}}
}
\newglossaryentry{intGibbsFreeEnergy}{
    type=latin,
    name={\ensuremath{g}},
    description={Intensive Gibbs free-energy of a system},
    unit={\si{\joule\per\kilo\gram}}
}

\newglossaryentry{entropyCreated}{
    type=latin,
    name={\ensuremath{S_{gen}}},
    description={%
        Entropy created or generated in a process undergone by a system
    },
    unit={\si{\joule\per\kelvin}}
}
\newglossaryentry{intEntropyCreated}{
    type=latin,
    name={\ensuremath{s_{gen}}},
    description={%
        Intensive entropy created or generated in a process undergone by a
        system
    },
    unit={\si{\joule\per\kelvin}}
}
\newglossaryentry{entropyCreatedRate}{
    type=latin,
    name={\ensuremath{{\transferRate{entropy}}_{gen}}},
    description={%
        Entropy created or generated in a process undergone by a system
    },
    unit={\si{\watt\per\kelvin}}
}
\newglossaryentry{intEntropyCreatedRate}{
    type=latin,
    name={\ensuremath{\dot{s}_{gen}}},
    description={%
        Intensive entropy created or generated in a process undergone by a
        system
    },
    unit={\si{\watt\per\kelvin}}
}

\newglossaryentry{chemicalPotential}{
    type=greek,
    name={\ensuremath{\mu}},
    description={%
        Chemical potential of a species crossing the boundary of a system
    },
    unit={\si{\joule\per\kelvin}}
}
\newglossaryentry{irreversibility}{
    type=latin,
    name={\ensuremath{I}},
    description={Irreversibility of a thermodynamical process},
    unit={\si{\joule}}
}
\newglossaryentry{intIrreversibility}{
    type=latin,
    name={\ensuremath{i}},
    description={Intensive irreversibility},
    unit={\si{\joule\per\kilo\gram}}
}
\newglossaryentry{irreversibilityRate}{
    type=latin,
    name={\ensuremath{\dot{I}}},
    description={Irreversibility rate of a thermodynamical process},
    unit={\si{\watt}}
}

\newglossaryentry{thermodynamicProperty}{
    type=hidden,
    name={\ensuremath{X}},
    description={%
        Generic extensive thermodynamic property of a system
    },
    unit={-}
}
\newglossaryentry{intThermodynamicProperty}{
    type=hidden,
    name={\ensuremath{x}},
    description={%
        Generic intensive thermodynamic property of a system
    },
    unit={-}
}
\newglossaryentry{thermodynamicSubstate}{
    type=greek,
    name={\ensuremath{\upsilon}},
    description={%
        Generic thermodynamic sub-state of a system, identified as the
        intensive counterpart of the generalized displacement producing work
        transfers
    },
    unit={-}
}
\newglossaryentry{generalizedForce}{
    type=greek,
    name={\ensuremath{\tau}},
    description={Generalized force applied to a system},
    unit={-}
}
\newglossaryentry{generalizedDisplacement}{
    type=greek,
    name={\ensuremath{\Upsilon}},
    description={Generalized displacement applied to a system},
    unit={-}
}
\newglossaryentry{heatTransfer}{
    type=latin,
    name={\ensuremath{Q}},
    description={Heat transfer interaction on the boundary of a system},
    unit={\si{\joule}}
}
\newglossaryentry{thermalConductivity}{
    type=latin,
    name={\ensuremath{k}},
    description={%
        Thermal conductivity of a material
    },
    unit={\si{\watt\per\meter\per\kelvin}}
}
\newglossaryentry{thermalDiffusivity}{
    type=greek,
    name={\ensuremath{\alpha}},
    description={%
        Thermal diffusivity of a material
    },
    unit={\si{\square\meter\per\second}}
}
\newglossaryentry{specificHeatTransfer}{
    type=latin,
    name={\ensuremath{q}},
    description={%
        Heat transfer interaction on the boundary of a system per unit
        mass
    },
    unit={\si{\joule\per\kilo\gram}}
}
\newglossaryentry{heatFlux}{
    type=latin,
    name={\ensuremath{q^{"}}},
    description={%
        Unidirection heat flux
    },
    unit={\si{\watt\per\square\meter}}
}
\newglossaryentry{heatFluxVector}{
    type=latin,
    name={\ensuremath{\vec{q}^{"}}},
    description={%
        Heat flux vector
    },
    unit={\si{\watt\per\square\meter}}
}
\newglossaryentry{logMeanTemperatureDifference}{
    type=hidden,
    name={\ensuremath{\Delta T_{\text{ml}}}},
    description={%
        Log mean tempratura difference
    },
    unit={\si{\kelvin}}
}
\newglossaryentry{specificHeatGeneration}{
    type=latin,
    name={\ensuremath{\dot{q}}},
    description={%
        Rate of heat generated per unit volume in the interior of a medium
    },
    unit={\si{\watt\per\cubic\meter}}
}
\newglossaryentry{heatFlowVector}{
    type=latin,
    name={\ensuremath{\vec{q}}},
    description={%
        Heat flux or heat flow vector, defined as the heat transfer per unit
        surface area
    },
    unit={\si{\watt\per\square\meter}}
}
\newglossaryentry{molarFlux}{
    type=latin,
    name={\ensuremath{N^{"}}},
    description={%
        Molar flux of a species
    },
    unit={\si{\mol\per\second}}
}
\newglossaryentry{massFlux}{
    type=latin,
    name={\ensuremath{n^{"}}},
    description={%
        Mass flux of a species
    },
    unit={\si{\kilo\gram\per\second\per\square\meter}}
}
\newglossaryentry{molarTransferRate}{
    type=latin,
    name={\ensuremath{N}},
    description={%
        Molar transfer rate of a species
    },
    unit={\si{\mol\per\second}}
}
\newglossaryentry{molarConcentration}{
    type=greek,
    name={\ensuremath{C}},
    description={Molar concentration},
    unit={\si{\kilo\mol\per\cubic\meter}}
}
\newglossaryentry{binaryDiffusionCoefficient}{
    type=latin,
    name={\ensuremath{D}},
    description={%
        Binary diffusion coefficent
    },
    unit={\si{\square\meter\per\second}}
}

\newglossaryentry{workTransfer}{
    type=latin,
    name={\ensuremath{W}},
    description={Generic work transfer interaction on the boundary of a system},
    unit={\si{\joule}}
}
\newglossaryentry{heatTransferRate}{
    type=latin,
    name={\ensuremath{\transferRate{heatTransfer}}},
    description={Heat transfer rate},
    unit={\si{\kilo\joule\per\second}}
}
\newglossaryentry{workTransferRate}{
    type=latin,
    name={\ensuremath{\transferRate{workTransfer}}},
    description={Work transfer rate},
    unit={\si{\kilo\joule\per\second}}
}
\newglossaryentry{specifcWorkRate}{
    type=latin,
    name={\ensuremath{w}},
    description={Work transfer rate},
    unit={\si{\kilo\joule\per\kilo\gram}}
}
\newglossaryentry{internalMechanicalPower}{
    type=latin,
    name={\ensuremath{\dot{w}_{int}}},
    description={%
        Internal mechanical power in a system, caused by the stress and
        deformation
    },
    unit={\si{\watt}}
}
\newglossaryentry{efficiency}{
    type=greek,
    name={\ensuremath{\eta}},
    description={Generic efficiency of a thermal machine or other system},
    unit={-}
}
\newglossaryentry{performanceCoeff}{
    type=greek,
    name={\ensuremath{\beta}},
    description={%
        Generic coefficient of performance of a refrigerator or heat pump
    },
    unit={-}
}
\newglossaryentry{secondLawEfficiency}{
    type=greek,
    name={\ensuremath{\gls{efficiency}_{\textsc{ii}}}},
    description={Efficiency of a thermal system in terms of the Second Law},
    unit={-}
}
\newglossaryentry{numberWorkSources}{
    type=latin,
    name={\ensuremath{m}},
    description={Number of work sources to a system},
    unit={}
}

\newglossaryentry{bulkModulus}{
    type=greek,
    name={\ensuremath{\kappa}},
    description={Bulk modulus},
    unit={\si{\pascal}}
}

\newglossaryentry{satTemperature}{
    type=latin,
    name={\ensuremath{\gls{temperature}_{SAT}}},
    description={Saturation temperature of a pure substance},
    unit={\si{\kelvin}}
}
\newglossaryentry{satPressure}{
    type=latin,
    name={\ensuremath{\gls{pressure}_{SAT}}},
    description={Saturation pressure of a pure substance},
    unit={\si{\pascal}}
}

\newglossaryentry{exergy}{
    type=latin,
    name={\ensuremath{E}},
    description={Generic symbol representing exergy},
    unit={\si{\joule}}
}
\newglossaryentry{exergyRate}{
    type=latin,
    name={\ensuremath{\dot{E}}},
    description={Generic symbol representing exergy rate},
    unit={\si{\watt}}
}
\newglossaryentry{flowExergy}{
    type=latin,
    name={\ensuremath{\Psi}},
    description={Flow exergy},
    unit={\si{\joule}}
}
\newglossaryentry{nonFlowExergy}{
    type=latin,
    name={\ensuremath{\Phi}},
    description={Non-flow exergy},
    unit={\si{\joule}}
}
\newglossaryentry{intFlowExergy}{
    type=latin,
    name={\ensuremath{\psi}},
    description={Intensive flow exergy},
    unit={\si{\joule\per\kilo\gram}}
}
\newglossaryentry{intNonFlowExergy}{
    type=latin,
    name={\ensuremath{\varphi}},
    description={Intensive non-flow exergy},
    unit={\si{\joule\per\kilo\gram}}
}
\newglossaryentry{specificHeat}{
    type=latin,
    name={\ensuremath{c}},
    description={Specific heat of a pure substance},
    unit={\si{\joule\per\kilo\gram\per\kelvin}}
}
\newglossaryentry{constVolumeSpecificHeat}{
    type=latin,
    name={\ensuremath{\gls{specificHeat}_{\gls{volume}}}},
    description={Constant-volume specific heat of a pure substance},
    unit={\si{\joule\per\kilo\gram\per\kelvin}}
}
\newglossaryentry{constPressureSpecificHeat}{
    type=latin,
    name={\ensuremath{\gls{specificHeat}_{\gls{pressure}}}},
    description={Constant-pressure specific heat of a pure substance},
    unit={\si{\joule\per\kilo\gram\per\kelvin}}
}
\newglossaryentry{specificHeatRatio}{
    type=latin,
    name={\ensuremath{k}},
    description={Specific heat ratio},
    unit={\si{-}}
}
\newglossaryentry{fugacity}{
    type=latin,
    name={\ensuremath{f}},
    description={Fugacity of a system},
    unit={\si{\pascal}}
}
\newglossaryentry{activity}{
    type=latin,
    name={\ensuremath{a}},
    description={Activity of a component in a mixture},
    unit={-}
}
\newglossaryentry{volumeExpansivity}{
    type=greek,
    name={\ensuremath{\alpha_{\gls{pressure}}}},
    description={Volume expansivity of a system},
    unit={\si{\per\kelvin}}
}
\newglossaryentry{isothermalCompressibility}{
    type=greek,
    name={\ensuremath{\beta_{\gls{temperature}}}},
    description={Isothermal compressibility of a system},
    unit={\si{\per\pascal}}
}

\newglossaryentry{volumetricThermalExpansionCoeff}{
    type=greek,
    name={\ensuremath{\beta}},
    description={Volumetric thermal expansion coefficient of a fluid},
    unit={\si{\per\kelvin}}
}
\newglossaryentry{latentHeat}{
    type=latin,
    name={\ensuremath{\gls{intEnthalpy}_{fg}}},
    description={Latent heat},
    unit={\si{\kilo\joule\per\kilo\gram}}
}
\newglossaryentry{adiabaticCompressibility}{
    type=greek,
    name={\ensuremath{\beta_{\gls{entropy}}}},
    description={Adiabatic compressibility of a system},
    unit={\si{\per\pascal}}
}
\newglossaryentry{moleFraction}{
    type=latin,
    name={\ensuremath{y}},
    description={%
        Mole fraction of a component in a mixture
    },
    unit={-}
}
\newglossaryentry{mixture}{
    type=subscript,
    name={\ensuremath{m}},
    description={%
        Indicates a proprty of a homogeneous mixture.
    }
}
\newglossaryentry{reactionExtent}{
    type=greek,
    name={\ensuremath{\varepsilon}},
    description={Extent of a chemical reaction (or degree of advancement)},
    unit={\si{\mol}}
}
\newglossaryentry{formationEnthalpy}{
    type=greek,
    name={\ensuremath{\molar{\gls{intEnthalpy}}^{\mathrm{0}}_{f}}},
    description={Enthalpy of formation of a component},
    unit={\si{\kilo\joule\per\kilo\mol}}
}
\newglossaryentry{formationGibbsFreeEnergy}{
    type=greek,
    name={\ensuremath{\molar{\gls{intGibbsFreeEnergy}}^{\mathrm{0}}_{f}}},
    description={Gibbs free energy of formation of a component},
    unit={\si{\kilo\joule\per\kilo\mol}}
}
\newglossaryentry{absoluteEntropy}{
    type=greek,
    name={\ensuremath{\molar{\gls{intEntropy}}^{\mathrm{0}}}},
    description={Absolute entropy of a substance},
    unit={\si{\kilo\joule\per\kilo\mol\per\kelvin}}
}
\newglossaryentry{standardState}{
    type=superscript,
    name={\ensuremath{\mathrm{0}}},
    description={Indicates the standard state}
}
\newglossaryentry{standardTemperature}{
    type=latin,
    name={\ensuremath{\gsuper{temperature}{standardState}}},
    description={Standard temperature, \SI{298.15}{\kelvin}},
    unit={\si{\kelvin}}
}
\newglossaryentry{standardPressure}{
    type=latin,
    name={\ensuremath{\gsuper{pressure}{standardState}}},
    description={Standard pressure, \SI{0.1}{\mega\pascal}},
    unit={\si{\mega\pascal}}
}
\newglossaryentry{carbonQuantity}{
    type=hidden,
    name={\ensuremath{\alpha}},
    description={%
        Quantity of carbon atoms in the generic
        $\mathrm{C}_{\alpha}\mathrm{H}_{\beta}\mathrm{O}_{\gamma}\mathrm{N}_{\delta}$
    },
    unit={-}
}
\newglossaryentry{hidrogenQuantity}{
    type=hidden,
    name={\ensuremath{\beta}},
    description={%
        Quantity of hidrogen atoms in the generic
        $\mathrm{C}_{\alpha}\mathrm{H}_{\beta}\mathrm{O}_{\gamma}\mathrm{N}_{\delta}$
    },
    unit={-}
}
\newglossaryentry{oxygenQuantity}{
    type=hidden,
    name={\ensuremath{\gamma}},
    description={%
        Quantity of oxigen atoms in the generic
        $\mathrm{C}_{\alpha}\mathrm{H}_{\beta}\mathrm{O}_{\gamma}\mathrm{N}_{\delta}$
    },
    unit={-}
}
\newglossaryentry{nitrogenQuantity}{
    type=hidden,
    name={\ensuremath{\delta}},
    description={%
        Quantity of nitrogen atoms in the generic
        $\mathrm{C}_{\alpha}\mathrm{H}_{\beta}\mathrm{O}_{\gamma}\mathrm{N}_{\delta}$
    },
    unit={-}
}
\newglossaryentry{chemicalGenericFuel}{
    type=hidden,
    name={\ensuremath{%
        \mathrm{C}_{\alpha}\mathrm{H}_{\beta}\mathrm{O}_{\gamma}\mathrm{N}_{\delta}%
    }},
    description={%
        Chemical formula for a generic fuel
    },
    unit={-}
}
\newglossaryentry{airFuelRatio}{
    type=latin,
    name={\ensuremath{\mathit{AC}}},
    description={Air-fuel ratio},
    unit={-}
}
\newglossaryentry{stoichiometricAirFuelRatio}{
    type=latin,
    name={\ensuremath{\mathit{AC_s}}},
    description={Stoichiometric or theoretical air-fuel ratio},
    unit={-}
}
\newglossaryentry{molarAirFuelRatio}{
    type=latin,
    name={\ensuremath{a_s}},
    description={Stoichiometric molar air-fuel ratio},
    unit={-}
}
\newglossaryentry{fuelAirRatio}{
    type=latin,
    name={\ensuremath{\mathit{CA}}},
    description={Fuel-air ratio},
    unit={-}
}
\newglossaryentry{stoichiometricFuelAirRatio}{
    type=latin,
    name={\ensuremath{\mathit{CA_s}}},
    description={Stoichiometric or theoretical fuel-air ratio},
    unit={-}
}
\newglossaryentry{equivalenceRatio}{
    type=latin,
    name={\ensuremath{\phi}},
    description={Air-fuel equivalent ratio},
    unit={-}
}
\newglossaryentry{rEquivalenceRatio}{
    type=latin,
    name={\ensuremath{\lambda}},
    description={Reciprocal of the air-fuel equivalent ratio},
    unit={-}
}
\newglossaryentry{chProducts}{
    type=subscript,
    name={\ensuremath{P}},
    description={Indicates the products of a chemical reaction}
}
\newglossaryentry{chReactants}{
    type=subscript,
    name={\ensuremath{R}},
    description={Indicates the reactants of a chemical reaction}
}
\newglossaryentry{flameAdiabaticTemperature}{
    type=latin,
    name={\ensuremath{\gls{temperature}_{ad}}},
    description={Flame adiabatic temperature},
    unit={\si{\kelvin}}
}
\newglossaryentry{combustionEnthalpy}{
    type=greek,
    name={\ensuremath{%
        \molar{\gls{intEnthalpy}}^{\mathrm{0}}_{\gls{chReactants}\gls{chProducts}}}%
    },
    description={Enthalpy of combustion of a fuel},
    unit={\si{\kilo\joule\per\kilo\mol}}
}
\newglossaryentry{LagrangeMultiplyer}{
    type=greek,
    name={\ensuremath{\lambda}},
    description={Lagrange multiplyer},
    unit={-}
}
\newglossaryentry{chEquilibriumConstant}{
    type=latin,
    name={\ensuremath{K}},
    description={Constant of equilibrium of a chemical reaction},
    unit={-}
}
\newglossaryentry{PoyntingFactor}{
    type=latin,
    name={\ensuremath{F}},
    description={Poynting factor},
    unit={-}
}

\newglossaryentry{molecularMass}{
    type=latin,
    name={\ensuremath{M}},
    description={Molecular mass},
    unit={\si{\kilo\mol}}
}

\newglossaryentry{convectionHeatTransferCoeff}{
    type=latin,
    name={\ensuremath{h}},
    description={Convection heat transfer coefficient},
    unit={\si{\watt\per\square\meter\kelvin}}
}
\newglossaryentry{meanConvectionHeatTransferCoeff}{
    type=hidden,
    name={\ensuremath{\avg{h}}},
    description={Mean convection heat transfer coefficient},
    unit={\si{\watt\per\square\meter\kelvin}}
}
\newglossaryentry{convectionMassTransferCoeff}{
    type=latin,
    name={\ensuremath{h_m}},
    description={Convection mass transfer coefficient},
    unit={\si{\meter\per\second}}
}
\newglossaryentry{meanConvectionMassTransferCoeff}{
    type=hidden,
    name={\ensuremath{\avg{h}_m}},
    description={Mean convection mass transfer coefficient},
    unit={\si{\meter\per\second}}
}
\newglossaryentry{conductionShapeFactor}{
    type=latin,
    name={\ensuremath{S}},
    description={Conduction shape factor},
    unit={\si{\meter}}
}
\newglossaryentry{freeStream}{
    type=subscript,
    name={\ensuremath{\infty}},
    description={Indicates free-stream properties}
}
\newglossaryentry{velocityLayerThickness}{
    type=latin,
    name={\ensuremath{\delta}},
    description={Thickness of the velocity boundary layer},
    unit={\si{\meter}}
}
\newglossaryentry{thermalLayerThickness}{
    type=latin,
    name={\ensuremath{\delta_t}},
    description={Thickness of the thermal boundary layer},
    unit={\si{\meter}}
}
\newglossaryentry{totalHeatTransferRate}{
    type=latin,
    name={\ensuremath{q}},
    description={%
        Total heat transfer rate
    },
    unit={\si{\watt}}
}
\newglossaryentry{thermalResistance}{
    type=latin,
    name={\ensuremath{R_t}},
    description={%
        Thermal resistance
    },
    unit={\si{\kelvin\per\watt}}
}
\newglossaryentry{convectiveThermalResistance}{
    type=hidden,
    name={\ensuremath{R_{t,\mathrm{conv}}}},
    description={%
        Convective thermal resistance
    },
    unit={\si{\kelvin\per\watt}}
}
\newglossaryentry{conductionThermalResistance}{
    type=hidden,
    name={\ensuremath{R_{t,\mathrm{cond}}}},
    description={%
        Thermal resistance for condution
    },
    unit={\si{\kelvin\per\watt}}
}
\newglossaryentry{radiationThermalResistance}{
    type=hidden,
    name={\ensuremath{R_{t,\mathrm{rad}}}},
    description={%
        Thermal resistance for radiation
    },
    unit={\si{\kelvin\per\watt}}
}
\newglossaryentry{totalThermalResistance}{
    type=hidden,
    name={\ensuremath{R_{\mathrm{tot}}}},
    description={%
        Total thermal resistance of a thermal circuit
    },
    unit={\si{\kelvin\per\watt}}
}
\newglossaryentry{globalHeatTransferCoeff}{
    type=hidden,
    name={\ensuremath{U}},
    description={%
        Global heat transfer coefficient
    },
    unit={\si{\watt\per\square\meter\kelvin}}
}

\newglossaryentry{electricalResistance}{
    type=hidden,
    name={\ensuremath{R_e}},
    description={%
        Electrical resistance
    },
    unit={\si{\ohm}}
}
\newglossaryentry{electricalCurrent}{
    type=hidden,
    name={\ensuremath{I}},
    description={%
        Electrical current
    },
    unit={\si{\ampere}}
}

\newglossaryentry{radiation}{
    type=subscript,
    name={\ensuremath{\mathrm{rad}}},
    description={Indicates radiation heat exchange}
}
\newglossaryentry{surroundings}{
    type=subscript,
    name={\ensuremath{\mathrm{viz}}},
    description={Indicates the properties of the surroundings surfaces}
}
\newglossaryentry{emissivePower}{
    type=hidden,
    name={\ensuremath{E}},
    description={%
        Emissive power of a surface
    },
    unit={\si{\watt\per\square\meter}}
}
\newglossaryentry{irradiation}{
    type=hidden,
    name={\ensuremath{G}},
    description={%
        Irradiation on a surface
    },
    unit={\si{\watt\per\square\meter}}
}
\newglossaryentry{StefanBoltzmannConstant}{
    type=hidden,
    name={\ensuremath{\sigma}},
    description={%
        Stefan-Boltazmann constant ($ =
        \SI{5.67e-8}{\watt\per\square\meter\kelvin^4}$)
    },
    unit={\si{\watt\per\square\meter\kelvin^4}}
}
\newglossaryentry{emissivity}{
    type=hidden,
    name={\ensuremath{\varepsilon}},
    description={%
        Emissivity of a surface
    },
    unit={\si{-}}
}
\newglossaryentry{absorptivity}{
    type=hidden,
    name={\ensuremath{\alpha}},
    description={%
        Absorptivity of a surface
    },
    unit={\si{-}}
}

%
%

\newglossaryentry{cvNumber}{
    type=latin,
    name={\ensuremath{N_{CV}}},
    description={Number of control volumes in a finite volume mesh},
    unit={\si{-}}
}

\newglossaryentry{centroid}{
    type=subscript,
    name={\ensuremath{C}},
    description={%
        Indicates variables evaluated at the centroid of a control volume
    }
}
\newglossaryentry{nbCentroid}{
    type=subscript,
    name={\ensuremath{N}},
    description={%
        Indicates variables evaluated at the centroid of a neighbor control
        volume to cell $V_C$
    }
}
\newglossaryentry{owner}{
    type=subscript,
    name={\ensuremath{\gls{centroid}}},
    description={%
        Indicates variables evaluated at the centroid of a the face owner
        control volume
    }
}
\newglossaryentry{neighbor}{
    type=subscript,
    name={\ensuremath{\gls{nbCentroid}}},
    description={%
        Indicates variables evaluated at the centroid of a face neighbor
        control volume
    }
}
\newglossaryentry{face}{
    type=subscript,
    name={\ensuremath{f}},
    description={%
        Indicate a face of a polyhedral control volume and a property evaluated
        at it
    }
}
\newglossaryentry{skewFace}{
    type=subscript,
    name={\ensuremath{\gls{face}^{\prime}}},
    description={%
        Indicates the point where the vector joining two face adjacent cell's
        centroids intercepts the face
    }
}

\newglossaryentry{fvCellVolume}{
    type=latin,
    name={\ensuremath{\gls{volume}_{\gls{centroid}}}},
    description={Volume of a cell with centroid $C$ in a finite volume mesh},
    unit={\si{\cubic\meter}}
}
\newglossaryentry{fvCellSurface}{
    type=latin,
    name={\ensuremath{\gls{surface}_{\gls{centroid}}}},
    description={Surface of a cell with centroid $C$ in a finite volume mesh},
    unit={\si{\square\meter}}
}
\newglossaryentry{fvFaceNormal}{
    type=latin,
    name={\ensuremath{\vec{S}_{\gls{face}}}},
    description={Normal vector to the face $f$ of a polyhedral cell},
    unit={\si{\square\meter}}
}
\newglossaryentry{joinCentroidVector}{
    type=latin,
    name={\ensuremath{\vec{d}_{\gls{centroid}\gls{nbCentroid}}}},
    description={%
        Vector joining the centroids of adjacent cells in a finite volume mesh
    },
    unit={\si{\meter}}
}
\newglossaryentry{skewnessVector}{
    type=latin,
    name={\ensuremath{\vec{m}}},
    description={%
        Vector joining the face centroid with the interception point between
        the face and the line between the owner and neighbour cells.
    },
    unit={\si{\meter}}
}
\newglossaryentry{facePyramidHeigth}{
    type=latin,
    name={\ensuremath{\vec{h}_{\gls{face}\gls{centroid}}}},
    description={%
        Heigth of a cell face pyramid -- is the opposite of the vector joining
        the cell centroid and the face centroid
    },
    unit={\si{\meter}}
}
\newglossaryentry{centroidFaceVector}{
    type=latin,
    name={\ensuremath{\vec{d}_{\gls{centroid}\gls{face}}}},
    description={%
        Vector joining the centroids of a cell \gls{fvCellVolume} and the
        centroid of a face \gls{face}
    },
    unit={\si{\meter}}
}
\newglossaryentry{ownerFaceVector}{
    type=latin,
    name={\ensuremath{\vec{d}_{\gls{owner}\gls{face}}}},
    description={%
        Vector joining the centroid of a face owner cell and the centroid of
        the face \gls{face}
    },
    unit={\si{\meter}}
}
\newglossaryentry{neighFaceVector}{
    type=latin,
    name={\ensuremath{\vec{d}_{\gls{neighbor}\gls{face}}}},
    description={%
        Vector joining the centroid of a face neighbor cell and the centroid of
        the face \gls{face}
    },
    unit={\si{\meter}}
}

\newglossaryentry{projCentroidNormalVec}{
    type=hidden,
    name={\ensuremath{\vec{d}_{fn}}},
    description={%
        Vector formed by the projection of \gls{joinCentroidVector}
        on \gls{sNormalVector}
    },
    unit={\si{\meter}}
}
\newglossaryentry{projCentroidNormalNorm}{
    type=latin,
    name={\ensuremath{d_{fn}}},
    description={%
        Projection of the vector \gls{joinCentroidVector} on the face normal
        \gls{sNormalVector}
    },
    unit={\si{\meter}}
}
\newglossaryentry{advWeightFactor}{
    type=hidden,
    name={\ensuremath{w}},
    description={%
        Weight of cell \gls{centroid} on the advective interpolation profile
    },
    unit={\si{-}}
}
\newglossaryentry{faceVolumeSwept}{
    type=latin,
    name={\ensuremath{\dot{V}_f}},
    description={%
        Volume swept by face \gls{face} of control volume \gls{fvCellVolume}
    },
    unit={\si{\cubic\meter\per\second}}
}
\newglossaryentry{normalDecomposition1}{
    type=latin,
    name={\ensuremath{\vec{\beta}}},
    description={%
        Vector joining the centroid of face \gls{face} and the neighbor cell
        centroid \gls{nbCentroid}
    },
    unit={\si{-}}
}
\newglossaryentry{normalDecomposition1Norm}{
    type=hidden,
    name={\ensuremath{\beta}},
    description={%
        Modulus of the vector joining the centroid of face \gls{face} and the
        neighbor cell centroid \gls{nbCentroid}
    },
    unit={\si{-}}
}
\newglossaryentry{normalDecomposition2}{
    type=greek,
    name={\ensuremath{\vec{\kappa}}},
        description={Complement vector of the decomposition of
        \gls{fvFaceNormal} in \gls{normalDecomposition1}},
        unit={\si{-}}
}
\newglossaryentry{fvInterpolationWeight}{
    type=hidden,
    name={\ensuremath{g}},
    description={%
        Generic symbol for the interpolation weights of the finite volume
        method
    },
    unit={\si{-}}
}
\newglossaryentry{joinCentroidCellFace}{
    type=latin,
    name={\ensuremath{\vec{d}_{\gls{face}\gls{centroid}}}},
    description={%
        Vector ligando os centroides \gls{centroid} da célula e de uma face
        \gls{face}
    },
    unit={\si{\meter}}
}
\newglossaryentry{joinNbCentroidCellFace}{
    type=latin,
    name={\ensuremath{\vec{d}_{\gls{face}\gls{nbCentroid}}}},
    description={%
        Vector ligando os centroides da célula vizinha \gls{nbCentroid} da
        célula e de uma face \gls{face}
    },
    unit={\si{\meter}}
}

\newglossaryentry{transportVariable}{
    type=greek,
    name={\ensuremath{\phi}},
    description={%
        Generic intensive (per unit mass) variable transported by a fluid flow
    },
    unit={$[\phi]/$\si{\kilo\gram}}
}
\newglossaryentry{integralTransportVariable}{
    type=greek,
    name={\ensuremath{\Phi}},
    description={%
        Generic intensive variable transported by a fluid flow integrated in a
        finite control volume
    },
    unit={$[\Phi]$}
}
\newglossaryentry{transportVariablePerVolume}{
    type=greek,
    name={\ensuremath{\varphi}},
    description={%
        Generic intensive (per unit volume) variable transported by a fluid
        flow
    },
    unit={$[\Phi]/$\si{\cubic\meter}}
}
\newglossaryentry{transportDiffusivity}{
    type=greek,
    name={\ensuremath{\Gamma^{\phi}}},
    description={Diffusivity of \gls{transportVariable}},
    unit={\si{\square\meter\per\second}}
}
\newglossaryentry{transportSource}{
    type=latin,
    name={\ensuremath{S^{\phi}}},
    description={%
        Source and/or sink terms of the differential transport equation of
        \gls{transportVariable}
    },
    unit={$[\phi]/$\si{\cubic\meter\per\second}}
}
\newglossaryentry{linearTransportSource}{
    type=latin,
    name={\ensuremath{\bar{S}^{\phi}}},
    description={%
        Mean source and/or sink terms of the integral transport equation of
        \gls{transportVariable}
    },
    unit={$[\phi]/$\si{\cubic\meter\per\second}}
}
\newglossaryentry{fvCoeffs}{
    type=latin,
    name={\ensuremath{a}},
    description={%
        Generic coefficients of the linearized transport equation for the
        volume $V_C$
    },
    unit={\si{\kilo\gram\per\second}}
}
\newglossaryentry{fvDiagCoeffs}{
    type=latin,
    name={\ensuremath{\gls{fvCoeffs}_{\gls{centroid}}}},
    description={%
        Diagonal coefficients of the linearized transport equation for the
        volume $V_C$
    },
    unit={\si{\kilo\gram\per\second}}
}
\newglossaryentry{fvOffDiagCoeffs}{
    type=latin,
    name={\ensuremath{\gls{fvCoeffs}_{\gls{nbCentroid}}}},
    description={%
        Off-diagonal coefficients of the linearized transport equation for the
        volume $V_C$
    },
    unit={\si{\kilo\gram\per\second}}
}
\newglossaryentry{fvMatrix}{
    type=latin,
    name={\ensuremath{\matrix{A}}},
    description={%
        Coefficients matrix of a system of equations assembled for a finite
        volume mesh
    },
    unit={$[\phi]$}
}
\newglossaryentry{sourceScalar}{
    type=hidden,
    name={\ensuremath{b}},
    description={%
        Source term of the linearized transport equation for a control volume
        $V_C$
    },
    unit={$[\phi]$\si{\kilo\gram\per\second}}
}
\newglossaryentry{fvSource}{
    type=hidden,
    name={\ensuremath{\cvec{b}}},
    description={%
        Source term of the linearized system equation for a finite volume mesh
    },
    unit={\si{-}}
}
\newglossaryentry{relaxationFactor}{
    type=hidden,
    name={\ensuremath{\alpha}},
    description={%
        Relaxation factor
    },
    unit={\si{-}}
}
\newglossaryentry{sourceVector}{
    type=latin,
    name={\ensuremath{\vec{b}}},
    description={%
        Source vector of the linearized momentum equations for a control volume
    },
    unit={$[\phi]$\si{\kilo\gram\per\second}}
}
\newglossaryentry{pressureCorrection}{
    type=latin,
    name={\ensuremath{p'}},
    description={%
        Pressure correction field in the pressure-velocity algorithms to solve
        the coupled Navier-Stokes equations
    },
    unit={\si{\pascal}}
}
\newglossaryentry{transportOperator}{
    type=hidden,
    name={\ensuremath{\matrix{H}}},
    description={Transport operator},
    unit={\si{-}}
}
\newglossaryentry{sourceOperator}{
    type=hidden,
    name={\ensuremath{\matrix{B}}},
    description={Source operator},
    unit={\si{-}}
}
\newglossaryentry{pressureDiffOperator}{
    type=hidden,
    name={\ensuremath{\matrix{D}}},
    description={Pressure diffusive operator},
    unit={\si{-}}
}

\newglossaryentry{meshNonOrthog}{
    type=latin,
    name={\ensuremath{mesh_{nonOrtho}}},
    description={Mesh non-orthogonality}
}

\newglossaryentry{meshSkewness}{
    type=latin,
    name={\ensuremath{mesh_{skew}}},
    description={Mesh skewness}
}

\newglossaryentry{faceTwist}{
    type=latin,
    name={\ensuremath{mesh_{faceTwist}}},
    description={Mesh face twist}
}

\newglossaryentry{faceWeight}{
    type=latin,
    name={\ensuremath{mesh_{faceWeight}}},
    description={Mesh face weight}
}

\newglossaryentry{faceVolumeRatio}{
    type=latin,
    name={\ensuremath{mesh_{faceVolRatio}}},
    description={Mesh face volume ratio}
}

\newglossaryentry{faceTriangTwist}{
    type=latin,
    name={\ensuremath{mesh_{faceTriTwist}}},
    description={Mesh face twist}
}

\newglossaryentry{cellConvexity}{
    type=latin,
    name={\ensuremath{mesh_{cellConcave}}},
    description={Mesh cells convexity: it measures if a cell is concave.}
}

\newglossaryentry{pyramidVolume}{
    type=latin,
    name={\ensuremath{mesh_{cellPyrVol}}},
    description={Mesh cells pyramids volume}
}

\newglossaryentry{cellTetQuality}{
    type=latin,
    name={\ensuremath{mesh_{tetQuality}}},
    description={Mesh cells tetrahedral decomposition quality}
}
\newglossaryentry{polyCellTensor}{
    type=latin,
    name={\ensuremath{\tensor{T}}},
    description={%
        Second-order tensor formed by the outer product of the face vector of a
        generic polyhedral cell
    }
}
\newglossaryentry{cellDeterminant}{
    type=latin,
    name={\ensuremath{mesh_{cellDeterminant}}},
    description={Mesh face twist}
}

%
%
\newglossaryentry{dynamicViscosity}{
    type=greek,
    name={\ensuremath{\mu}},
    description={Dynamic viscosity of a fluid},
    unit={\si{\pascal\second}}
}
\newglossaryentry{surfaceTension}{
    type=greek,
    name={\ensuremath{\sigma}},
    description={Surface tension},
    unit={\si{\newton\per\meter}}
}
\newglossaryentry{secondViscosity}{
    type=greek,
    name={\ensuremath{\lambda}},
    description={%
        Second viscosity of a fluid (sometimes referred to as
        \emph{bulk viscosity})
    },
    unit={\si{\pascal\second}}
}
\newglossaryentry{kinematicViscosity}{
    type=greek,
    name={\ensuremath{\nu}},
    description={Kinematic viscosity of a fluid},
    unit={\si{\square\meter\per\second}}
}
\newglossaryentry{pressure}{
    type=latin,
    name={\ensuremath{p}},
    description={Pressure field of a fluid flow},
    unit={\si{\pascal}}
}
\newglossaryentry{viscousDissipationRateFunction}{
    type=greek,
    name={\ensuremath{\Phi}},
    description={Viscous dissipation rate function},
    unit={\si{\watt\per\cubic\meter}}
}
\newglossaryentry{meshDiffusivity}{
    type=greek,
    name={\ensuremath{\gamma}},
    description={%
        Mesh diffusivity for the Laplace equation governing the mesh motion
    },
    unit={\si{-}}
}
\newglossaryentry{centroidToBoundaryDistance}{
    type=latin,
    name={\ensuremath{l}},
    description={Cell centroid distance to a selected boundary},
    unit={\si{\meter}}
}
\newglossaryentry{viscousCauchyStress}{
    type=greek,
    name={\ensuremath{\gvec{\tau}}},
    description={Viscous part of the Cauchy stress tensor of a fluid flow},
    unit={\si{\pascal}}
}
\newglossaryentry{viscousCauchyStressComp}{
    type=hidden,
    name={\ensuremath{\tau}},
    description={Viscous part of the Cauchy stress tensor of a fluid flow},
    unit={\si{\pascal}}
}
\newglossaryentry{vorticityTensor}{
    type=greek,
    name={\ensuremath{\tensor{\Omega}}},
    description={Vorticity or spin tensor},
    unit={\si{\per\second}}
}
\newglossaryentry{vorticityTensorComp}{
    type=hidden,
    name={\ensuremath{\Omega}},
    description={Vorticity or spin tensor component},
    unit={\si{\per\second}}
}
\newglossaryentry{vorticity}{
    type=greek,
    name={\ensuremath{\gvec{\omega}}},
    description={Vorticity vector},
    unit={\si{\per\second}}
}
\newglossaryentry{vorticityComp}{
    type=hidden,
    name={\ensuremath{\omega}},
    description={Vorticity vector component},
    unit={\si{\per\second}}
}
\newglossaryentry{flowDilatation}{
    type=hidden,
    name={\ensuremath{\mathcal{D}}},
    description={%
        Dilatation of a fluid flow defined as the divergence of the velocity
        field%
    },
    unit={\si{\per\second}}
}
\newglossaryentry{surfaceDeformationRateTensor}{
    type=hidden,
    name={\ensuremath{\tensor{B}}},
    description={%
        Surface deformation rate tensor of a fluid flow
    },
    unit={\si{\per\second}}
}
\newglossaryentry{circulation}{
    type=hidden,
    name={\ensuremath{\Gamma}},
    description={Circulation},
    unit={\si{\square\meter\per\second}}
}
\newglossaryentry{ReynoldsNumber}{
    type=latin,
    name={\ensuremath{Re}},
    description={Reynolds number},
    unit={\si{-}}
}
\newglossaryentry{PecletNumber}{
    type=latin,
    name={\ensuremath{Pe}},
    description={Péclet number},
    unit={\si{-}}
}
\newglossaryentry{frictionCoefficient}{
    type=latin,
    name={\ensuremath{C_f}},
    description={Friction coefficient},
    unit={\si{-}}
}
\newglossaryentry{frictionFactor}{
    type=latin,
    name={\ensuremath{f}},
    description={Friction factor for head loss computation in internal flow},
    unit={\si{-}}
}
\newglossaryentry{MachNumber}{
    type=latin,
    name={\ensuremath{Ma}},
    description={Mach number},
    unit={\si{-}}
}
\newglossaryentry{soundSpeed}{
    type=latin,
    name={\ensuremath{c}},
    description={Sound speed},
    unit={\si{\meter\per\second}}
}
\newglossaryentry{WeberNumber}{
    type=latin,
    name={\ensuremath{We}},
    description={Weber number},
    unit={\si{-}}
}
\newglossaryentry{FroudeNumber}{
    type=latin,
    name={\ensuremath{Fr}},
    description={Froude number},
    unit={\si{-}}
}
\newglossaryentry{EulerNumber}{
    type=latin,
    name={\ensuremath{Eu}},
    description={Euler number},
    unit={\si{-}}
}
\newglossaryentry{CavitationNumber}{
    type=latin,
    name={\ensuremath{Ca}},
    description={Cavitation number},
    unit={\si{-}}
}
\newglossaryentry{CourantNumber}{
    type=latin,
    name={\ensuremath{Co}},
    description={Courant number},
    unit={\si{-}}
}
\newglossaryentry{PrandtlNumber}{
    type=latin,
    name={\ensuremath{Pr}},
    description={%
        Prandtl number
    },
    unit={\si{-}}
}
\newglossaryentry{SchmidtNumber}{
    type=latin,
    name={\ensuremath{Sc}},
    description={%
        Schmidt number
    },
    unit={\si{-}}
}
\newglossaryentry{NusseltNumber}{
    type=latin,
    name={\ensuremath{Nu}},
    description={%
        Nusselt number
    },
    unit={\si{-}}
}
\newglossaryentry{SherwoodNumber}{
    type=latin,
    name={\ensuremath{Sh}},
    description={%
        Sherwood number
    },
    unit={\si{-}}
}
\newglossaryentry{BiotNumber}{
    type=latin,
    name={\ensuremath{Bi}},
    description={Biot number},
    unit={\si{-}}
}
\newglossaryentry{GrashofNumber}{
    type=latin,
    name={\ensuremath{Gr}},
    description={Grashof number},
    unit={\si{-}}
}
\newglossaryentry{RayleighNumber}{
    type=latin,
    name={\ensuremath{Ra}},
    description={Rayleigh number},
    unit={\si{-}}
}
\newglossaryentry{LewisNumber}{
    type=latin,
    name={\ensuremath{Le}},
    description={Lewis number},
    unit={\si{-}}
}
\newglossaryentry{FourierNumber}{
    type=latin,
    name={\ensuremath{Fo}},
    description={Fourier number},
    unit={\si{-}}
}
\newglossaryentry{shearRate}{
    type=latin,
    name={\ensuremath{\dot{\gamma}}},
    description={%
        Shear rate components in a fluid flow
    },
    unit={\si{\per\second}}
}
\newglossaryentry{yieldStress}{
    type=hidden,
    name={\ensuremath{\tau_C}},
    description={Yield stress of a Herschel-Bulkley fluid},
    unit={\si{\pascal}}
}
\newglossaryentry{consistency}{
    type=hidden,
    name={\ensuremath{k_n}},
    description={Consistency of a Herschel-Bulkley fluid},
    unit={\si{\pascal\second^n}}
}
\newglossaryentry{indexFlow}{
    type=hidden,
    name={\ensuremath{n}},
    description={Index flow of a Herschel-Bulkley fluid},
    unit={\si{-}}
}
\newglossaryentry{apparentViscosity}{
    type=greek,
    name={\ensuremath{\eta^{\gls{fluid}}}},
    description={Apparent viscosity of a non-Newtonian fluid},
    unit={\si{\pascal\second}}
}
\newglossaryentry{CassonCoefficient}{
    type=latin,
    name={\ensuremath{k}},
    description={Consistency coefficient of Casson's model},
    unit={\si{\pascal\second}}
}

\newglossaryentry{firstInvariant}{
    type=latin,
    name={\ensuremath{I_1}},
    description={First principal invariant of the deformation tensors},
    unit={\si{-}}
}
\newglossaryentry{secondInvariant}{
    type=latin,
    name={\ensuremath{I_2}},
    description={Second principal invariant of the deformation tensors},
    unit={\si{-}}
}
\newglossaryentry{thirdInvariant}{
    type=latin,
    name={\ensuremath{I_3}},
    description={Third principal invariant of the deformation tensors},
    unit={\si{-}}
}
\newglossaryentry{modifiedSecondInvariant}{
    type=latin,
    name={\ensuremath{J_2}},
    description={Modified second invariant of the rate of deformation tensor},
    unit={\si{-}}
}

%
%
\newglossaryentry{elasticModuliTensor}{
    type=latin,
    name={\ensuremath{\fourthTensor{C}}},
    description={Elastic moduli tensor},
    unit={\si{\pascal}}
}
\newglossaryentry{elasticModuliTensorComp}{
    type=hidden,
    name={\ensuremath{C}},
    description={Elastic moduli tensor component},
    unit={\si{\pascal}}
}
\newglossaryentry{YoungModulus}{
    type=latin,
    name={\ensuremath{E}},
    description={Young's modulus of a solid},
    unit={\si{\pascal}}
}
\newglossaryentry{shearModulus}{
    type=latin,
    name={\ensuremath{G}},
    description={Shear modulus of a solid},
    unit={\si{\pascal}}
}
\newglossaryentry{OgdenCoeffs}{
    type=greek,
    name={\ensuremath{\mu}},
    description={Generic representation of Ogden's law material constants},
    unit={\si{\pascal}}
}
\newglossaryentry{PoissonRatio}{
    type=greek,
    name={\ensuremath{\nu^{\gls{solid}}}},
    description={Poisson's ratio of a solid},
    unit={\si{-}}
}
\newglossaryentry{plasticYieldStress}{
    type=greek,
    name={\ensuremath{\sigma_Y}},
    description={Yield stress for plastic deformation of a solid},
    unit={\si{\pascal}}
}
\newglossaryentry{strainEnergyFunction}{
    type=greek,
    name={\ensuremath{\Psi}},
    description={%
        Deformation work function or strain energy function
    },
    unit={\si{\joule\per\cubic\meter}}
}
\newglossaryentry{deformationWorkFunction}{
    type=latin,
    name={\ensuremath{\Psi}},
    description={%
        Deformation work function or strain energy function -- function of
        \gls{rightCauchyGreenDeformation}. Energy from deformation work per
        unit volume
    },
    unit={\si{\joule\per\cubic\meter}}
}
\newglossaryentry{lameConst1}{
    type=greek,
    name={\ensuremath{\mu^{\gls{solid}}}},
    description={First Lamé's constant of a solid},
    unit={\si{\pascal}}
}
\newglossaryentry{lameConst2}{
    type=greek,
    name={\ensuremath{\lambda^{\gls{solid}}}},
    description={Second Lamé's constant of a solid},
    unit={\si{\pascal}}
}
\newglossaryentry{nominalStress}{
    type=latin,
    name={\ensuremath{\tensor{P}}},
    description={Nominal stress tensor},
    unit={\si{\pascal}}
}
\newglossaryentry{nominalStressComp}{
    type=hidden,
    name={\ensuremath{P}},
    description={Nominal stress tensor component},
    unit={\si{\pascal}}
}
\newglossaryentry{strainRateTensor}{
    type=latin,
    name={\ensuremath{\tensor{D}}},
    description={Rate of deformation tensor},
    unit={\si{\per\second   }}
}
\newglossaryentry{strainRateTensorComp}{
    type=hidden,
    name={\ensuremath{D}},
    description={Rate of deformation tensor component},
    unit={\si{\per\second}}
}
\newglossaryentry{deformationGradient}{
    type=latin,
    name={\ensuremath{\tensor{F}}},
    description={Deformation gradient tensor},
    unit={\si{-}}
}
\newglossaryentry{elastic}{
    type=superscript,
    name={\ensuremath{e}},
    description={Superscript indicating elastic part of a deformation},
    unit={\si{-}}
}
\newglossaryentry{plastic}{
    type=superscript,
    name={\ensuremath{p}},
    description={Superscript indicating plastic part of a deformation},
    unit={\si{-}}
}
\newglossaryentry{deformationGradientComp}{
    type=hidden,
    name={\ensuremath{F}},
    description={Deformation gradient tensor component},
    unit={\si{-}}
}
\newglossaryentry{rotationTensor}{
    type=latin,
    name={\ensuremath{\tensor{R}}},
    description={Rotation tensor},
    unit={\si{-}}
}

\newglossaryentry{stretch}{
    type=greek,
    name={\ensuremath{\lambda}},
    description={%
        Uniaxial stretch of a solid deforming
    },
    unit={\si{-}}
}
\newglossaryentry{deformationGradComp}{
    type=hidden,
    name={\ensuremath{F}},
    description={Deformation gradient tensor component},
    unit={\si{-}}
}
\newglossaryentry{solidDisplacement}{
    type=latin,
    name={\ensuremath{\vec{u}}},
    description={Solid displacement vector},
    unit={m}
}
\newglossaryentry{solidDisplacementComp}{
    type=hidden,
    name={\ensuremath{u}},
    description={Solid displacement vector component},
    unit={\si{-}}
}
\newglossaryentry{xSolidDisplacement}{
    type=hidden,
    name={\ensuremath{u_{\gls{xAxis}}}},
    description={%
        Solid displacement vector component in the x direction of Cartesian
        coordinates
    },
    unit={\si{-}}
}
\newglossaryentry{ySolidDisplacement}{
    type=hidden,
    name={\ensuremath{u_{\gls{yAxis}}}},
    description={%
        Solid displacement vector component in the y direction of Cartesian
        coordinates
    },
    unit={\si{-}}
}
\newglossaryentry{zSolidDisplacement}{
    type=hidden,
    name={\ensuremath{u_{\gls{zAxis}}}},
    description={%
        Solid displacement vector component in the z direction of Cartesian
        coordinates
    },
    unit={\si{-}}
}
\newglossaryentry{secondPiolaKirchhoffStress}{
    type=latin,
    name={\ensuremath{\tensor{S}}},
    description={Second Piola-Kirchhoff stress tensor},
    unit={\si{\pascal}}
}
\newglossaryentry{secondPiolaKirchhoffStressComp}{
    type=hidden,
    name={\ensuremath{S}},
    description={Second Piola-Kirchhoff stress tensor component},
    unit={\si{\pascal}}
}
\newglossaryentry{KirchhoffStress}{
    type=greek,
    name={\ensuremath{\tensor{\sigma}^{\mathrm{K}}}},
    description={Kirchhoff stress tensor},
    unit={\si{\pascal}}
}
\newglossaryentry{KirchhoffStressComp}{
    type=hidden,
    name={\ensuremath{\sigma^{\mathrm{K}}}},
    description={Kirchhoff stress tensor component},
    unit={\si{\pascal}}
}
\newglossaryentry{GLstrain}{
    type=latin,
    name={\ensuremath{\tensor{E}}},
    description={Green-Lagrange strain tensor},
    unit={\si{-}}
}
\newglossaryentry{leftCauchyGreenDeformation}{
    type=latin,
    name={\ensuremath{\tensor{B}}},
    description={Left Cauchy-Green deformation tensor},
    unit={\si{-}}
}
\newglossaryentry{rightCauchyGreenDeformation}{
    type=latin,
    name={\ensuremath{\tensor{C}}},
    description={Right Cauchy-Green deformation tensor},
    unit={\si{-}}
}
\newglossaryentry{2PKstressComp}{
    type=hidden,
    name={\ensuremath{S}},
    description={Second Piola-Kirchhoff stress tensor component},
    unit={\si{\pascal}}
}
\newglossaryentry{GLstrainComp}{
    type=hidden,
    name={\ensuremath{E}},
    description={Green-Lagrange strain tensor component},
    unit={\si{-}}
}
\newglossaryentry{leftCauchyGreenDeformationComp}{
    type=hidden,
    name={\ensuremath{B}},
    description={Left Green-Cauchy deformation tensor component},
    unit={\si{-}}
}
\newglossaryentry{rightCauchyGreenDeformationComp}{
    type=hidden,
    name={\ensuremath{C}},
    description={Right Green-Cauchy deformation tensor component},
    unit={\si{-}}
}
\newglossaryentry{linearStrain}{
    type=greek,
    name={\ensuremath{\tensor{\varepsilon}}},
    description={Linear or engineering strain tensor},
    unit={\si{-}}
}
\newglossaryentry{linearStrainComp}{
    type=hidden,
    name={\ensuremath{\varepsilon}},
    description={Linear or engineering strain tensor},
    unit={\si{-}}
}

\newglossaryentry{trueLinearStrain}{
    type=greek,
    name={\ensuremath{\tensor{e}}},
    description={True or logarithmic strain tensor},
    unit={\si{-}}
}


\newglossaryentry{tensorInvariant}{
    type=hidden,
    name={\ensuremath{I}},
    description={},
    unit={\si{-}}
}
\newglossaryentry{fourthInvariant}{
    type=latin,
    name={\ensuremath{I_4}},
    description={%
        Fourth invariant of the right Cauchy-Green deformation tensor with
        direction information
    },
    unit={\si{-}}
}
\newglossaryentry{fifthInvariant}{
    type=latin,
    name={\ensuremath{I_5}},
    description={%
        Third invariant of the right Cauchy-Green deformation tensor with
        directional information
    },
    unit={\si{-}}
}
\newglossaryentry{sixthInvariant}{
    type=latin,
    name={\ensuremath{I_6}},
    description={%
        Sixth invariant of the right Cauchy-Green deformation tensor with
        directional information
    },
    unit={\si{-}}
}
\newglossaryentry{seventhInvariant}{
    type=latin,
    name={\ensuremath{I_7}},
    description={%
        Seventh invariant of the right Cauchy-Green deformation tensor with
        directional information
    },
    unit={\si{-}}
}
\newglossaryentry{eighthInvariant}{
    type=latin,
    name={\ensuremath{I_8}},
    description={%
        Eighth invariant of the right Cauchy-Green deformation tensor with
        directional information
    },
    unit={\si{-}}
}

\newglossaryentry{MooneyCoeffs}{
    type=hidden,
    name={\ensuremath{c}},
    description={%
        Coefficients of Rivlin series expansion of the strain-energy function
    },
    unit={\si{\kilo\joule\per\cubic\meter}}
}
\newglossaryentry{OgdenExponents}{
    type=hidden,
    name={\ensuremath{\alpha}},
    description={Exponents of Ogden's strain-energy function},
    unit={\si{-}}
}
\newglossaryentry{FungArgumentFunction}{
    type=latin,
    name={\ensuremath{Q}},
    description={%
        Function of the strain tensor components used in the generic Fung-type
        models
    },
    unit={\si{-}}
}
\newglossaryentry{fiberDirection}{
    type=latin,
    name={\ensuremath{\vec{m}}},
    description={%
        Vector of the preferred direction of a fiber reinforced material
    },
    unit={\si{-}}
}
\newglossaryentry{orientationTensor}{
    type=latin,
    name={\ensuremath{\tensor{M}}},
    description={Orientation tensor},
    unit={\si{-}}
}
\newglossaryentry{orientationTensorComp}{
    type=hidden,
    name={\ensuremath{M}},
    description={Orientation tensor component},
    unit={\si{-}}
}
\newglossaryentry{fiberDirectionComp}{
    type=hidden,
    name={\ensuremath{m}},
    description={%
        Vector component of the preferred direction of a fiber reinforced
        material
    },
    unit={\si{-}}
}
\newglossaryentry{groundSubstance}{
    type=subscript,
    name={\ensuremath{g}},
    description={Ground substance}
}
\newglossaryentry{collagen}{
    type=subscript,
    name={\ensuremath{c}},
    description={Collagen fibers}
}
\newglossaryentry{wallLumenRatio}{
    type=latin,
    name={\ensuremath{\mathit{WLR}}},
    description={Wall to lumen ratio},
    unit={\si{-}}
}

%
%
\newglossaryentry{fsiInterface}{
    type=greek,
    name={\ensuremath{\gls{domainBoundary}^{\gls{fs}}}},
    description={Fluid-solid interface  = $\Lambda^f \cap \Lambda^s$},
    unit={\si{-}}
}
\newglossaryentry{fsiInterfaceFluid}{
    type=greek,
    name={\ensuremath{\gls{domainBoundary}_{fluid}^{\gls{fs}}}},
    description={%
        Fluid mesh boundary corresponding to the fluid-solid interface
    },
    unit={\si{-}}
}
\newglossaryentry{fsiInterfaceSolid}{
    type=greek,
    name={\ensuremath{\gls{domainBoundary}_{solid}^{\gls{fs}}}},
    description={%
        Solid mesh boundary corresponding to the fluid-solid interface
    },
    unit={\si{-}}
}
\newglossaryentry{fsiTolerance}{
    type=greek,
    name={\ensuremath{{\epsilon}_0}},
    description={Tolerance of the FSI coupling iterations},
    unit={\si{-}}
}
\newglossaryentry{fluidSolver}{
    type=latin,
    name={\ensuremath{\bm{\mathcal{F}}}},
    description={Symbolic representation of the fluid solver},
    unit={\si{-}}
}
\newglossaryentry{solidSolver}{
    type=latin,
    name={\ensuremath{\bm{\mathcal{S}}}},
    description={Symbolic representation of the solid solver},
    unit={\si{-}}
}
\newglossaryentry{addedMassOperator}{
    type=latin,
    name={\ensuremath{\bm{\mathcal{M}_{\mathrm{a}}}}},
    description={Symbolic representation of the added-mass operator},
    unit={\si{-}}
}
\newglossaryentry{addedMassEigenvalue}{
    type=greek,
    name={\ensuremath{\mu_\mathrm{a}}},
    description={Eigenvalue of the added-mass operator},
    unit={\si{-}}
}
\newglossaryentry{fsiTraction}{
    type=latin,
    name={\ensuremath{\cvec{y}}},
    description={%
        Solid solver input: traction exerted by the flow on the FSI interface
    },
    unit={\si{\pascal}}
}
\newglossaryentry{fsiInterfaceDispl}{
    type=latin,
    name={\ensuremath{\cvec{d}}},
    description={Position of the FSI interface},
    unit={\si{\meter}}
}
\newglossaryentry{fsDisplOutput}{
    type=latin,
    name={\ensuremath{\cvec{\tilde{d}}}},
    description={FSI interface position after a coupling iteration},
    unit={\si{\meter}}
}
\newglossaryentry{fsiResidualOperator}{
    type=latin,
    name={\ensuremath{\bm{\mathcal{R}}}},
    description={%
        Residual operator resulted from the fixed-point formulation of the FSI
        problem
    },
    unit={\si{\meter}}
}
\newglossaryentry{fsiInterfaceDoF}{
    type=latin,
    name={\ensuremath{N^{\gls{fs}}}},
    description={Number of degrees of freedom on the FSI interface},
    unit={\si{-}}
}
\newglossaryentry{fsiResidual}{
    type=latin,
    name={\ensuremath{\cvec{r}}},
    description={Discrete residual vector of the coupling iterations},
    unit={\si{\meter}}
}
\newglossaryentry{fsiReuse}{
    type=latin,
    name={\ensuremath{q}},
    description={Number of time-steps reused in the IQN-ILS algorithm},
    unit={\si{-}}
}

%
%
\newglossaryentry{peakSystole}{
    type=subscript,
    name={\ensuremath{ps}},
    description={%
        Indicates variables defined at the peak systole instant
    }
}
\newglossaryentry{lowDiastole}{
    type=subscript,
    name={\ensuremath{ld}},
    description={%
        Indicates variables defined at the low diastole instant
    }
}
\newglossaryentry{aneurysm}{
    type=subscript,
    name={\ensuremath{ia}},
    description={%
        Indicates variables defined or integrated on an aneurysm surface
    }
}
\newglossaryentry{convexHull}{
    type=subscript,
    name={\ensuremath{ch}},
    description={%
        Indicates variables defined or integrated on an aneurysm surface
        convex hull
    }
}
\newglossaryentry{ostium}{
    type=subscript,
    name={\ensuremath{o}},
    description={%
        Indicates variables defined or integrated on an aneurysm ostium
        surface
    }
}

\newglossaryentry{domeHeight}{
    type=latin,
    name={\ensuremath{h_d}},
    description={%
        Maximum height of an aneurysm's dome perpendicular to ostium
        surface
    },
    unit={\si{\meter}}
}
\newglossaryentry{maximumDomeHeight}{
    type=latin,
    name={\ensuremath{h_{max}}},
    description={%
        Maximum height of an aneurysm's dome, measured from the ostium center
    },
    unit={\si{\meter}}
}
\newglossaryentry{bulgeHeight}{
    type=latin,
    name={\ensuremath{h_b}},
    description={%
        Bulge height of an aneurysm's dome
    },
    unit={\si{\meter}}
}
\newglossaryentry{neckDiameter}{
    type=latin,
    name={\ensuremath{d_n}},
    description={Maximum diameter of an aneurysm's neck},
    unit={\si{\meter}}
}
\newglossaryentry{domeDiameter}{
    type=latin,
    name={\ensuremath{d_d}},
    description={Maximum diameter of an aneurysm's dome},
    unit={\si{\meter}}
}
\newglossaryentry{aspectRatio}{
    type=latin,
    name={\ensuremath{\mathit{AR}}},
    description={%
        Aspect ratio of an aneurysm, defined as the ratio between dome height
        and neck diameter
    },
    unit={\si{-}}
}
\newglossaryentry{meanBloodFlowRate}{
    type=latin,
    name={\ensuremath{\bar{q}_a}},
    description={Mean blood flow rate through an artery section},
    unit={\si{\milli\litre\per\second}}
}
\newglossaryentry{timeBloodFlowRate}{
    name={\ensuremath{q_a}},
    description={%
        Blood flow rate over time through an artery section
    },
    unit={\si{\milli\litre\per\second}}
}
\newglossaryentry{normBloodFlowRate}{
    name={\ensuremath{q^{*}}},
    description={%
        Normalized blood flow rate profile through the ICA section measured
        experimentally for a population.
    },
    unit={\si{-}}
}
\newglossaryentry{arteryDiameter}{
    type=latin,
    name={\ensuremath{d_{pa}}},
    description={Diameter of an aneurysm's parent artery section},
    unit={\si{\meter}}
}

\newglossaryentry{bottleneckFactor}{
    type=latin,
    name={\ensuremath{\mathit{BF}}},
    description={Bottleneck factor},
    unit={\si{-}}
}
\newglossaryentry{bulgeLocation}{
    type=latin,
    name={\ensuremath{\mathit{BL}}},
    description={Bulge location},
    unit={\si{-}}
}
\newglossaryentry{sizeRatio}{
    type=latin,
    name={\ensuremath{\mathit{SR}}},
    description={Size ratio},
    unit={\si{-}}
}
\newglossaryentry{convexityRatio}{
    type=latin,
    name={\ensuremath{\mathit{CR}}},
    description={Convexity ratio},
    unit={\si{-}}
}
\newglossaryentry{isoperimetricRatio}{
    type=latin,
    name={\ensuremath{\mathit{IPR}}},
    description={Isoperimetric ratio},
    unit={\si{-}}
}
\newglossaryentry{undulationIndex}{
    type=latin,
    name={\ensuremath{\mathit{UI}}},
    description={Undulation index},
    unit={\si{-}}
}
\newglossaryentry{ellipticityIndex}{
    type=latin,
    name={\ensuremath{\mathit{EI}}},
    description={Ellipticity index},
    unit={\si{-}}
}
\newglossaryentry{nonsphericityIndex}{
    type=latin,
    name={\ensuremath{\mathit{NSI}}},
    description={Nonsphericity index},
    unit={\si{-}}
}
\newglossaryentry{conicityParameter}{
    type=latin,
    name={\ensuremath{\mathit{CP}}},
    description={Conicity Parameter},
    unit={\si{-}}
}
\newglossaryentry{firstPrincipalCurvature}{
    type=greek,
    name={\ensuremath{\kappa_{1}}},
    description={First principal curvature of a surface},
    unit={\si{\per\meter}}
}
\newglossaryentry{secondPrincipalCurvature}{
    type=greek,
    name={\ensuremath{\kappa_{2}}},
    description={Second principal curvature of a surface},
    unit={\si{\per\meter}}
}
\newglossaryentry{meanCurvature}{
    type=latin,
    name={\ensuremath{H}},
    description={Mean curvature of a surface},
    unit={\si{\per\meter}}
}
\newglossaryentry{GaussianCurvature}{
    type=latin,
    name={\ensuremath{K}},
    description={Gaussian curvature of a surface},
    unit={\si{\per\square\meter}}
}
\newglossaryentry{areaAvgGaussianCurvature}{
    type=latin,
    name={\ensuremath{\mathit{GAA}}},
    description={Area-averaged Gaussian curvature of a surface},
    unit={\si{\per\square\milli\meter}}
}
\newglossaryentry{areaAvgMeanCurvature}{
    type=latin,
    name={\ensuremath{\mathit{MAA}}},
    description={Area-averaged mean curvature of a surface},
    unit={\si{\per\milli\meter}}
}
\newglossaryentry{l2NormGaussianCurvature}{
    type=latin,
    name={\ensuremath{\mathit{GLN}}},
    description={L2-norm of the Gaussian curvature field of a surface},
    unit={\si{-}}
}
\newglossaryentry{l2NormMeanCurvature}{
    type=latin,
    name={\ensuremath{\mathit{MLN}}},
    description={L2-norm of the mean curvature of a surface},
    unit={\si{-}}
}

\newglossaryentry{wallShearStressVector}{
    type=greek,
    name={\ensuremath{ \vec{\tau}_w }},
    description={%
        Wall shear stress vector defined on a vessel and aneurysm surface
    },
    unit={\si{\pascal}}
}
\newglossaryentry{wallShearStressMag}{
    type=hidden,
    name={\ensuremath{{\tau}_w}},
    description={%
        Wall shear stress magnitude defined on a vessel and aneurysm surface
    },
    unit={\si{\pascal}}
}
\newglossaryentry{timeAvgWallShearStress}{
    type=latin,
    name={\ensuremath{\mathit{TAWSS}}},
    description={%
        Time-average WSS field
    },
    unit={\si{\pascal\per\meter}}
}

\newglossaryentry{wallShearStressGradient}{
    type=latin,
    name={\ensuremath{\vec{G}}},
    description={%
        Wall shear stress gradient vector, defined on the surface
        $pq$-coordinate system
    },
    unit={\si{\pascal\per\meter}}
}
\newglossaryentry{wallShearStressSpatialGradient}{
    type=latin,
    name={\ensuremath{\avg{G}}},
    description={%
        Temporal-average of the wall shear stress (spatial) gradient vector
        magnitude, defined on the surface $pq$-coordinate system,
        \gls{wallShearStressGradient}
    },
    unit={\si{\pascal\per\meter}}
}
\newglossaryentry{timeAvgWallShearStressGradient}{
    type=latin,
    name={\ensuremath{\mathit{TAWSSG}}},
    description={%
        Surface gradient of the time-averaged wall shear stress gradient
        vector, defined on the surface $p$-coordinate direction (the flow
        direction)
    },
    unit={\si{\pascal\per\meter}}
}
\newglossaryentry{avgShearDirectionVector}{
    type=latin,
    name={\ensuremath{\vec{p}}},
    description={Mean flow direction adjacent to an artery's lumen},
    unit={\si{-}}
}
\newglossaryentry{transShearDirectionVector}{
    type=latin,
    name={\ensuremath{\vec{q}}},
    description={%
        Transversal direction to the mean flow direction (\vec{p})
    },
    unit={\si{-}}
}
\newglossaryentry{oscillatoryShearIndex}{
    type=latin,
    name={\ensuremath{\mathit{OSI}}},
    description={The oscillatory shear index},
    unit={\si{-}}
}
\newglossaryentry{relativeResidenceTime}{
    type=latin,
    name={\ensuremath{\mathit{RRT}}},
    description={The relative residence time indicator},
    unit={\si{-}}
}
\newglossaryentry{gradientOscillatoryNumber}{
    type=latin,
    name={\ensuremath{\mathit{GON}}},
    description={The gradient oscillatory number},
    unit={\si{-}}
}
\newglossaryentry{aneurysmFormationIndicator}{
    type=latin,
    name={\ensuremath{\mathit{AFI}}},
    description={The \textit{potential} aneurysm formation indicator},
    unit={\si{-}}
}
\newglossaryentry{cardiacPeriod}{
    type=latin,
    name={\ensuremath{T_c}},
    description={Cardiac period},
    unit={\si{\second}}
}
\newglossaryentry{lowShearArea}{
    type=latin,
    name={\ensuremath{\mathit{lsa}}},
    description={Normalized area of low WSS defined on the aneurysm surface},
    unit={\si{-}}
}
\newglossaryentry{avgParentArteryWSS}{
    type=latin,
    name={\ensuremath{\avg{\tau}_{w,pa}}},
    description={%
        Averaged parent artery WSS, defined in the anterior portion of the
        parent artery
    },
    unit={\si{\pascal}}
}
\newglossaryentry{lowWSSReference}{
    type=latin,
    name={\ensuremath{(\gls{wallShearStressMag})_{low}}},
    description={Low WSS reference},
    unit={\si{-}}
}
\newglossaryentry{wssPulsatilityIndex}{
    type=latin,
    name={\ensuremath{\mathit{WSSPI}}},
    description={Pulsatility index of the wall shear stress magnitude},
    unit={\si{-}}
}
\newglossaryentry{wssTemporalGradient}{
    type=latin,
    name={\ensuremath{\mathit{WSSTG}}},
    description={%
        Maximal temporal derivative of the wall shear stress magnitude
    },
    unit={\si{\pascal\per\second}}
}
\newglossaryentry{transWallShearStress}{
    type=latin,
    name={\ensuremath{\mathit{transWSS}}},
    description={%
        Temporal average of the wall shear stress vector along its average
        transversal direction
    },
    unit={\si{\pascal}}
}
\newglossaryentry{wssDivergence}{
    type=latin,
    name={\ensuremath{\mathrm{divWSS}}},
    description={Divergence of the normalized wall shear stress vector field},
    unit={\si[per-mode=reciprocal]{\pascal\per\milli\meter}}
}
%
%
\newglossaryentry{speedup}{
    type=latin,
    name={\ensuremath{s}},
    description={Speedup},
    unit={\si{-}}
}
\newglossaryentry{residualVector}{
    type=latin,
    name={\ensuremath{\cvec{r}}},
    description={%
        Residual vector of a linear system $\matrix{A} \cvec{x} = \cvec{b}$
    },
    unit={\si{-}}
}
\newglossaryentry{residualNorm}{
    type=hidden,
    name={\ensuremath{R_s}},
    description={%
        Scaled normalized residual of a linear system in an iterative solver
    },
    unit={\si{-}}
}
\newglossaryentry{scaleFactor}{
    type=latin,
    name={\ensuremath{F_s}},
    description={Scale factor used for scaling the residual norm},
    unit={\si{-}}
}
\newglossaryentry{identityMatrix}{
    type=hidden,
    name={\ensuremath{\matrix{I}}},
    description={Identity matrix of $\realnumbers^{N \times N}$},
    unit={\si{-}}
}

\newglossaryentry{turbIntegralLength}{
    type=latin,
    name={\ensuremath{\mathcal{L}}},
    description={Length integral scale of turbulent flow},
    unit={\si{\meter}}
}
\newglossaryentry{turbIntegralTime}{
    type=latin,
    name={\ensuremath{\mathcal{T}}},
    description={Time integral scale of turbulent flow},
    unit={\si{\second}}
}
\newglossaryentry{turbIntegralVelocity}{
    type=latin,
    name={\ensuremath{\mathcal{V}}},
    description={Velocity integral scale of turbulent flow},
    unit={\si{\meter\per\second}}
}
\newglossaryentry{KolmogorovLength}{
    type=latin,
    name={\ensuremath{\eta}},
    description={Kolmogorov length scale of turbulent flow},
    unit={\si{\meter}}
}
\newglossaryentry{KolmogorovTime}{
    type=latin,
    name={\ensuremath{\tau}},
    description={KOlmogorov time scale of turbulent flow},
    unit={\si{\second}}
}
\newglossaryentry{KolmogorovVelocity}{
    type=latin,
    name={\ensuremath{\upsilon}},
    description={Kolmogorov velocity scale of turbulent flow},
    unit={\si{\meter\per\second}}
}
\newglossaryentry{fluctuationVelocity}{
    type=latin,
    name={\ensuremath{\vec{u^{'}}}},
    description={Vetor de velocidade flutuante},
    unit={\si{\meter\per\second}}
}
\newglossaryentry{meanVelocity}{
	type=latin,	
    name={\ensuremath{\overline{\gls{velocityComp}}}},				
	description={Vetor de velocidade média},
	unit={\si{\meter\per\second}}
}
\newglossaryentry{yPlus}{
    type=latin,
    name={\ensuremath{y^+}},
    description={Dimensionless wall distance},
    unit={-}
}
\newglossaryentry{turbulenceIntensity}{
    type=latin,
    name={\ensuremath{I_t}},
    description={Turbulence intensity for inlet boundaries},
    unit={\si{-}}
}

\newglossaryentry{firstCellSize}{
    type=latin,
    name={\ensuremath{h}},
    description={The distance nearest to the wall of the first cell},
    unit={\si{\meter}}
}

\newglossaryentry{boundaryLayerThickness}{
    type=latin,
    name={\ensuremath{\delta}},
    description={Boundary-layer thickness},
    unit={\si{\meter}}
}
\newglossaryentry{velocityPlus}{
    type=latin,
    name={\ensuremath{u^{+}}},
    description={Dimensionless velocity in the turbulent boundary layer},
    unit={\si{\meter\per\second}}
}
\newglossaryentry{frictionVelocity}{
    type=latin,
    name={\ensuremath{u_{\tau}}},
    description={Friction velocity},
    unit={\si{\meter\per\second}}
}
\newglossaryentry{turbKineticEnergy}{
    type=latin,
    name={\ensuremath{k}},
    description={Energia cinética turbulenta por unidade de massa},
    unit={\si{\square\meter\per\square\second}}
}

\newglossaryentry{turbDissipationRate}{
    type=greek,
    name={\ensuremath{\varepsilon}},
    description={Taxa de dissipação da energia cinética turbulenta},
    unit={\si{\square\meter\per\cubic\second}}
}

\newglossaryentry{turbDynamicViscosity}{
    type=greek,
    name={\ensuremath{\mu_{\text{t}}}},
    description={Viscosidade din\^amica turbulenta},
    unit={\si{\pascal\second}}
}
\newglossaryentry{turbViscosity}{
    type=greek,
    name={\ensuremath{\nu_{\text{t}}}},
    description={Viscosidade cinemática turbulenta},
    unit={\si{\square\meter\per\second}}
}
\newglossaryentry{eddyViscosityParameter}{
    type=greek,
    name={\ensuremath{\tilde{\nu}}},
    description={%
        Kinematic eddy viscosity parameter of the Spalart-Allmaras models%
    },
    unit={\si{\square\meter\per\second}}
}
\newglossaryentry{wallDampingFunction}{
    type=greek,
    name={\ensuremath{f_{\nu 1}}},
    description={%
        Wall-damping function of the Spalart-Allmaras model%
    },
    unit={\si{-}}
}

\newglossaryentry{effTurbViscosity}{
    type=greek,
    name={\ensuremath{\nu_{\text{ef}}}},
    description={Viscosidade cinemática efetiva},
    unit={\si{\square\meter\per\second}}
}

\newglossaryentry{effkDiffusivity}{
    type=latin,
    name={\ensuremath{d_{\gls{turbKineticEnergy},\text{ef}}}},
    description={Difusividade efetiva de $k$},
    unit={\si{\square\meter\per\second}}
}

\newglossaryentry{effEpsilonDiffusivity}{
    type=latin,
    name={\ensuremath{d_{\gls{turbDissipationRate},\text{ef}}}},
    description={Difusividade efetiva de $\epsilon$},
    unit={\si{\square\meter\per\second}}
}

\newglossaryentry{effOmegaDiffusivity}{
    type=latin,
    name={\ensuremath{d_{\omega,\text{ef}}}},
    description={Difusividade efetiva de $\omega$},
    unit={\si{\square\meter\per\second}}
}

\newglossaryentry{effPhiDiffusivity}{
    type=latin,
    name={\ensuremath{d_{\phi,\text{ef}}}},
    description={Difusividade efetiva de $\phi$},
    unit={\si{\square\meter\per\second}}
}

\newglossaryentry{turbKineticEnergyProduction}{
    type=latin,
    name={\ensuremath{P_{\gls{turbKineticEnergy}}}},
    description={Produção de energia cinética turbulenta},
    unit={\si{\square\meter\per\cubic\second}}
}

\newglossaryentry{limitedTurbProduction}{
    type=latin,
    name={\ensuremath{P_{k}^{'}}},
    description={Produção de energia cinética turbulenta limitado},
    unit={\si{\square\meter\per\cubic\second}}
}

\newglossaryentry{limitedOmegaTurbProduction}{
    type=latin,
    name={\ensuremath{P_{\omega}^{'}}},
    description={Produção de energia cinética turbulenta limitado},
    unit={\si{\square\meter\per\cubic\second}}
}

\newglossaryentry{specificDissipationRate}{
    type=greek,
    name={\ensuremath{\omega}},
    description={Turbulence frequency},
    unit={\si{\per\second}}
}

\newglossaryentry{F1}{
    type=latin,
    name={\ensuremath{F_{1}}},
    description={Função do modelo k-$\omega$ SST},
    unit={-}
}

\newglossaryentry{F2}{
    type=latin,
    name={\ensuremath{F_{2}}},
    description={Função do modelo k-$\omega$ SST},
    unit={-}
}

\newglossaryentry{nearestDistWall}{
    type=latin,
    name={\ensuremath{y_{\perp}}},
    description={Distância mais próxima da parede},
    unit={\si{\meter}}
}

\newglossaryentry{cdkw}{
    type=latin,
    name={\ensuremath{cd_{k\omega}}},
    description={Parte positiva do termo cruzado de difusão da equação de transporte de $\omega$},
    unit={\si{1\per\second^{4}}}
}

\newglossaryentry{psi}{
    type=latin,
    name={\ensuremath{\psi}},
    description={Coeficientes do modelo de turbulência k-$omega$ SST},
    unit={-}
}


\newglossaryentry{cmu}{
    type=latin,
    name={\ensuremath{C_{\mu}}},
    description={Constante do modelo de turbulência},
    unit={-}
}

\newglossaryentry{kPrandtlNumber}{
    type=greek,
    name={\ensuremath{\sigma_{k}}},
    description={Número de Prandtl turbulento para $k$},
    unit={-}
}

\newglossaryentry{epsilonPrandtlNumber}{
    type=greek,
    name={\ensuremath{\sigma_{\epsilon}}},
    description={Número de Prandtl turbulento para $\epsilon$},
    unit={-}
}
\newglossaryentry{turbFrequencyPrandtlNumber}{
    type=greek,
    name={\ensuremath{\sigma_{\omega}}},
    description={Turbulence frequency Prandtl number},
    unit={-}
}

\newglossaryentry{alphaPhi}{
    type=greek,
    name={\ensuremath{\alpha_{\phi}}},
    description={Inverso do número de Prandtl turbulento},
    unit={-}
}

\newglossaryentry{a1}{
    type=latin,
    name={\ensuremath{a_{1}}},
    description={Constante do modelo de turbulência},
    unit={-}
}

\newglossaryentry{b1}{
    type=latin,
    name={\ensuremath{b_{1}}},
    description={Constante do modelo de turbulência},
    unit={-}
}

\newglossaryentry{c1}{
    type=latin,
    name={\ensuremath{c_{1}}},
    description={Constante do modelo de turbulência},
    unit={-}
}

\newglossaryentry{C1epsilon}{
    type=latin,
    name={\ensuremath{C_{1\gls{turbDissipationRate}}}},
    description={Constante do modelo de turbulência},
    unit={-}
}

\newglossaryentry{C2epsilon}{
    type=latin,
    name={\ensuremath{C_{2\gls{turbDissipationRate}}}},
    description={Constante do modelo de turbulência},
    unit={-}
}

\newglossaryentry{beta}{
    type=greek,
    name={\ensuremath{\beta}},
    description={Constante do modelo de turbulência},
    unit={-}
}

\newglossaryentry{betaStar}{
    type=greek,
    name={\ensuremath{\beta^{*}}},
    description={Constante do modelo de turbulência},
    unit={-}
}

\newglossaryentry{gamma}{
    type=greek,
    name={\ensuremath{\gamma}},
    description={Constante do modelo de turbulência},
    unit={-}
}

\newglossaryentry{sigmaOmega1}{
    type=greek,
    name={\ensuremath{\sigma_{\omega 1}}},
    description={Constante do modelo de turbulência},
    unit={-}
}

\newglossaryentry{sigmaOmega2}{
    type=greek,
    name={\ensuremath{\sigma_{\omega 2}}},
    description={Constante do modelo de turbulência},
    unit={-}
}

\newglossaryentry{alphak1}{
    type=greek,
    name={\ensuremath{\alpha_{k 1}}},
    description={Constante do modelo de turbulência},
    unit={-}
}

\newglossaryentry{alphak2}{
    type=greek,
    name={\ensuremath{\alpha_{k 2}}},
    description={Constante do modelo de turbulência},
    unit={-}
}

\newglossaryentry{alphaOmega1}{
    type=greek,
    name={\ensuremath{\alpha_{\omega 1}}},
    description={Constante do modelo de turbulência},
    unit={-}
}

\newglossaryentry{alphaOmega2}{
    type=greek,
    name={\ensuremath{\alpha_{\omega 2}}},
    description={Constante do modelo de turbulência},
    unit={-}
}

\newglossaryentry{beta1}{
    type=greek,
    name={\ensuremath{\beta_{1}}},
    description={Constante do modelo de turbulência},
    unit={-}
}

\newglossaryentry{beta2}{
    type=greek,
    name={\ensuremath{\beta_{2}}},
    description={Constante do modelo de turbulência},
    unit={-}
}

\newglossaryentry{gamma1}{
    type=greek,
    name={\ensuremath{\gamma_{1}}},
    description={Constante do modelo de turbulência},
    unit={-}
}

\newglossaryentry{gamma2}{
    type=greek,
    name={\ensuremath{\gamma_{2}}},
    description={Constante do modelo de turbulência},
    unit={-}
}
\newglossaryentry{ReynoldsTensor}{
    type=greek,
    name={\ensuremath{\tensor{\tau^{R}}}},
    description={Tensor das tensões de Reynolds},
    unit={\si{\per\second}}
}
\newglossaryentry{ReynoldsTensorComp}{
    type=hidden,
    name={\ensuremath{\tau^{R}}},
    description={Tensor das tensões de Reynolds},
    unit={\si{\per\second}}
}

\newglossaryentry{meanStrainRateTensor}{
    type=latin,
    name={\ensuremath{\overline{\gls{strainRateTensor}}}},
    description={Tensor taxa de deformação média},
    unit={\si{\per\second}}
}


\newglossaryentry{mesh}{
    type=hidden,
    name={\ensuremath{M}},
    description={%
        Símbolo genérico representando uma malha computacional
    },
    unit={\si{-}}
}
\newglossaryentry{coarse}{
    type=subscript,
    name={\ensuremath{c}},
    description={%
        Indica propriedades da malha mais grosseira (\textit{coarse})
    },
    unit={\si{-}}
}
\newglossaryentry{intermediate}{
    type=subscript,
    name={\ensuremath{i}},
    description={%
        Indica propriedades da malha intermediária
    },
    unit={\si{-}}
}
\newglossaryentry{fine}{
    type=subscript,
    name={\ensuremath{f}},
    description={%
        Indica propriedades da malha mais refinada (\textit{finer})
    },
    unit={\si{-}}
}
\newglossaryentry{meshCellsNumber}{
    type=hidden,
    name={\ensuremath{N_M}},
    description={%
        Number of cells in a computational mesh
    },
    unit={\si{-}}
}
\newglossaryentry{meshSurfaceCellDensity}{
    type=hidden,
    name={\ensuremath{\rho_{S}}},
    description={%
        Cells surface density in a computational mesh
    },
    unit={\si{cells\per\milli\square\meter}}
}
\newglossaryentry{meshVolumeCellDensity}{
    type=hidden,
    name={\ensuremath{\rho_{V}}},
    description={%
        Cells volumetric density in a computational mesh
    },
    unit={\si{cells\per\milli\cubic\meter}}
}
\newglossaryentry{maxEdgeSize}{
    type=hidden,
    name={\ensuremath{l_e}},
    description={%
        Maximum edge length size in a computational mesh
    },
    unit={\si{\milli\meter}}
}
\newglossaryentry{meshSize}{
    type=hidden,
    name={\ensuremath{h}},
    description={%
        Edge length size of a generic structured computational mesh
    },
    unit={\si{\milli\meter}}
}
\newglossaryentry{meshRefinementRatio}{
    type=hidden,
    name={\ensuremath{r}},
    description={%
        Ratio between element size of systematically refined meshes
    },
    unit={\si{-}}
}
\newglossaryentry{fvmOrder}{
    type=hidden,
    name={\ensuremath{p}},
    description={%
        Formal order of accuracy of the Finite Volume Method
    },
    unit={\si{-}}
}
\newglossaryentry{realFvmOrder}{
    type=hidden,
    name={\ensuremath{\tilde{p}}},
    description={%
        Real or practical order of accuracy of the Finite Volume Method
    },
    unit={\si{-}}
}
\newglossaryentry{solutionDifference}{
    type=latin,
    name={\ensuremath{\epsilon}},
    description={%
        Diferença (absoluta ou relativa) entre as soluções de duas malhas
        sistematicamente refinadas
    },
    unit={\si{-}}
}
\newglossaryentry{discretizationError}{
    type=latin,
    name={\ensuremath{E^{\mathrm{R}}}},
    description={%
        Discretization error of a particular mesh computed using Richardson's
        extrapolation
    },
    unit={\si{-}}
}
\newglossaryentry{truncationError}{
    type=latin,
    name={\ensuremath{e^{\mathrm{t}}}},
    description={%
        Truncation error of a discretization scheme.
    },
    unit={\si{-}}
}
\newglossaryentry{gridConvergenceIndex}{
    type=latin,
    name={\ensuremath{\mathit{GCI}}},
    description={%
        Grid convergence index
    },
    unit={\si{-}}
}
\newglossaryentry{gciSafetyFactor}{
    type=latin,
    name={\ensuremath{F_s}},
    description={%
        Safety factor defined with the grid convergence index
    },
    unit={\si{-}}
}

%% file: acronyms.tex

\newacronym[category=standard,type=hidden]{1d}{1D}{one-dimensional}
\newacronym[category=standard,type=hidden]{2d}{2D}{two-dimensional}
\newacronym[category=standard,type=hidden]{3d}{3D}{three-dimensional}
\newacronym[category=standard,type=hidden]{4d}{4D}{four-dimensional}

\newacronym[category=standard,type=hidden]{vmtk}{VMTK}{Vascular Modeling Toolkit}
\newacronym[category=standard,type=hidden]{vtk}{VTK}{Visualization Toolkit}

\newacronym{cfd}{CFD}{Computational Fluid Dynamics}
\newacronym{csd}{CSD}{Computational Solid Dynamics}
\newacronym{cae}{CAE}{Computer-Aided Engineering}
\newacronym{fea}{FEA}{Finite Element Analysis}
\newacronym{cem}{CEM}{Computational Electromagnetic}
\newacronym{mbd}{MBD}{Multi-body Dynamics}
\newacronym{fsi}{FSI}{Fluid-Solid Interaction}

\newacronym{pde}{PDE}{partial differential equations}
\newacronym{fvm}{FVM}{Finite Volume Method}
\newacronym{fdm}{FDM}{Finite Difference Method}
\newacronym{fem}{FEM}{Finite Element Method}
\newacronym{ale}{ALE}{arbitrary Lagrangian-Eulerian}
\newacronym{iqn-ils}{IQN-ILS}{Interface Quasi-Newton-Implicit Jacobian Least-Squares}
\newacronym[category=never-short,type=hidden]{bc}{BC}{boundary condition}

\newacronym[category=only-short,type=hidden]{simple}{SIMPLE}{Semi-Implicit Method for Pressure Linked Equations}
\newacronym[category=only-short,type=hidden]{piso}{PISO}{Pressure Implicit with Splitting Operators}

\newacronym[category=never-short,type=hidden]{am}{AM}{added-mass}
\newacronym[category=never-short,type=hidden]{dnf}{DNF}{Dirichlet-Neumann formulation}
\newacronym[category=never-short,type=hidden]{dof}{DOF}{degrees of freedom}
\newacronym[category=never-short,type=hidden]{pae}{PAE}{peri-aneurysmal environment}

\newacronym{ia}{CA}{cerebral aneurysm}
\newacronym{aaa}{AAA}{abdominal aortic aneurysm}
\newacronym{voi}{VOI}{volume of interest}
\newacronym{dsa}{DSA}{digital subtraction angiography}
\newacronym{cta}{CTA}{computational tomography angiography}
\newacronym{wlr}{WLR}{wall-to-lumen ratio}
\newacronym{sah}{SAH}{subarachnoid hemorrhage}

\newacronym{wss}{WSS}{wall shear stress}
\newacronym{tawss}{TAWSS}{time-averaged wall shear stress}
\newacronym{wsstg}{WSSTG}{maximum wall shear stress temporal gradient}
\newacronym{wsssg}{WSSSG}{wall shear stress surface gradient}
\newacronym{transwss}{transWSS}{transversal wall shear stress}
\newacronym{osi}{OSI}{oscillatory shear index}
\newacronym{afi}{AFI}{aneurysm formation indicator}
\newacronym{lsa}{LSA}{low shear area}

\newacronym[category=never-short,type=hidden]{pswss}{PSWSS}{peak-systole WSS}
\newacronym[category=never-short,type=hidden]{gon}{GON}{gradient oscillatory number}
\newacronym[category=never-short,type=hidden]{rrt}{RRT}{relative residence time}
\newacronym[category=never-short,type=hidden]{wsspi}{WSSPI}{wall shear stress pulsatility index}
\newacronym{tawssg}{TAWSSG}{time-averaged WSS gradient}
\newacronym[category=never-short,type=hidden]{pica}{PICA}{posterior inferior cerebellar artery}
\newacronym[category=never-short,type=hidden]{pca}{PCA}{posterior cerebral artery}

\newacronym[category=never-short,type=hidden]{mca}{MCA}{middle cerebral artery}
\newacronym[category=never-short,type=hidden]{ica}{ICA}{internal carotid artery}
\newacronym[category=never-short,type=hidden]{aca}{ACA}{anterior cerebral artery}
\newacronym[category=never-short,type=hidden]{acoa}{ACoA}{anterior communicating artery}
\newacronym[category=never-short,type=hidden]{ba}{BA}{basilar artery}
\newacronym[category=never-short,type=hidden]{va}{VA}{vertebral arteries}
\newacronym[category=never-short,type=hidden]{oa}{OA}{ophthalmic artery}

\newacronym[category=standard,type=hidden]{fapesp}{FAPESP}{São Paulo Research Foundation}
\newacronym[category=standard,type=hidden]{unesp}{UNESP}{São Paulo State University}

%% file: local-glossary.tex

\newacronym[category=never-short,type=hidden]{hbp}{HBP}{Beneficiência Portuguesa Hospital}

\newacronym[type=hidden,category=only-short]{case1}{cICA1}{Case ICA 1}
\newacronym[type=hidden,category=only-short]{case3}{cMCA1}{Case MCA 1}
\newacronym[type=hidden,category=only-short]{case5}{cMCA2}{Case MCA 2}
\newacronym[type=hidden,category=only-short]{case7}{cMCA3}{Case MCA 3}
\newacronym[type=hidden,category=only-short]{case1bp}{cICA2}{Case ICA 2}
\newacronym[type=hidden,category=only-short]{case2bp}{cICA3}{Case ICA 3}

\newcommand{\materialcoeff}[3]{%
    \ifthenelse{\isempty{#3}}%
        {\ensuremath{\gls{#1}_{#2}}}
        {\ensuremath{\gls{#1}_{#2#3}}}
}

\newacronym[category=standard,type=hidden]{mri}{MRI}{magnetic resonance imaging}
\newacronym[category=never-short,type=hidden]{1wfsi}{1WFSI}{one-way fluid-solid interaction}

\newacronym[category=standard,type=hidden]{uiats}{UIATS}{unruptured \gls{ia} treatment score}
\newacronym[category=standard,type=hidden]{rrs}{RRS}{rupture resamblance score}
\newacronym[category=never-short,type=hidden]{uwm}{UWM}{uniform-wall model}
\newacronym[category=never-short,type=hidden]{awm}{AWM}{abnormal-wall model}
\newacronym{sd}{SD}{standard deviation}

\newglossaryentry{vasculature}{
    type=subscript,
    name={\ensuremath{v}},
    description={%
        Indicates variables defined or integrated on the vasculature surface
    }
}
\newglossaryentry{parentArtery}{
    type=subscript,
    name={\ensuremath{pa}},
    description={%
        Indicates variables defined or integrated on the parent artery surface
        of an aneurysm
    }
}
\newglossaryentry{branch}{
    type=subscript,
    name={\ensuremath{b}},
    description={%
        Indicates variables defined on the branches of a vasculature
    }
}
\newglossaryentry{populationAvgDiameter}{
    type=latin,
    name={\ensuremath{d_{avg}}},
    description={%
        Populational-average diameter of the ICA section
    },
    unit={\si{\milli\meter}}
}
\newglossaryentry{aneurysmPulsatility}{
    type=greek,
    name={\ensuremath{\delta_{v}}},
    description={Pulsatility of an intracranial aneurysm},
    unit={\si{-}}
}
\newglossaryentry{distanceToNeckLine}{
    type=latin,
    name={\ensuremath{g_n}},
    description={%
        Local geodesic distance to the aneurysm neck contour
    },
    unit={\si{\milli\meter}}
}
\newglossaryentry{distanceToNeckLineMax}{
    type=latin,
    name={\ensuremath{g_{n,max}}},
    description={%
        Maximum local geodesic distance to the aneurysm neck contour
    },
    unit={\si{\milli\meter}}
}
\newglossaryentry{lumenDiameter}{
    type=latin,
    name={\ensuremath{d_l}},
    description={%
        Vasculature lumen diameter at a specified section
    },
    unit={\si{\milli\meter}}
}
\newglossaryentry{intracranialPressure}{
    type=latin,
    name={\ensuremath{\gls{pressure}_{o}}},
    description={Intracranial pressure},
    unit={\si{\pascal}}
}
\newglossaryentry{patientBloodFlowRate}{
    name={\ensuremath{q_p}},
    description={%
        Blood flow rate over time through an artery section of a particular
        patient
    },
    unit={\si{\milli\litre\per\second}}
}
\newglossaryentry{ellipticPatch}{
    type=subscript,
    name={\ensuremath{E}},
    description={%
        Elliptic patches of a surface
    }
}
\newglossaryentry{hyperbolicPatch}{
    type=subscript,
    name={\ensuremath{H}},
    description={%
        Hyperbolic patches of a surface
    }
}
\newglossaryentry{rupturedGroup}{
    type=latin,
    name={\ensuremath{\mathcal{R}}},
    description={%
        The group of ruptured aneurysms
    },
    unit={\si{-}}
}
\newglossaryentry{unrupturedGroup}{
    type=latin,
    name={\ensuremath{\mathcal{U}}},
    description={%
        The group of unruptured aneurysms
    },
    unit={\si{-}}
}
\newglossaryentry{pValue}{
    type=hidden,
    name={\ensuremath{p}},
    description={P-value of statistical tests},
    unit={\si{-}}
}
\newglossaryentry{significanceLevel}{
    type=hidden,
    name={\ensuremath{\alpha}},
    description={Significance level for statistical tests},
    unit={\si{-}}
}
\newglossaryentry{standardDeviation}{
    type=hidden,
    name={\ensuremath{\mathit{SD}}},
    description={Standard-deviation of a sample's distribution},
    unit={\si{-}}
}
\newglossaryentry{SpearmanCoeff}{
    type=greek,
    name={\ensuremath{\rho_{\mathrm{S}}}},
    description={Spearman's correlation coefficient},
    unit={\si{-}}
}
\newglossaryentry{PearsonCoeff}{
    type=greek,
    name={\ensuremath{\rho_{\mathrm{P}}}},
    description={Pearson's correlation coefficient},
    unit={\si{-}}
}
\newglossaryentry{lambda2VortexId}{
    type=greek,
    name={\ensuremath{\lambda_{2}}},
    description={Lambda2 parameter of vortex identification},
    unit={\si[per-mode=reciprocal]{\per\second\squared}}
}
\newglossaryentry{VonMisesStress}{
    type=greek,
    name={\ensuremath{\gls{CauchyStressComp}_{0}}},
    description={Von Mises or equivalent stress},
    unit={\si{\pascal}}
}
\newglossaryentry{maxPrincipalCauchyStress}{
    type=greek,
    name={\ensuremath{\gls{CauchyStressComp}_{1}}},
    description={Maximum principal component of the Cauchy stress tensor},
    unit={\si{\pascal}}
}
\newglossaryentry{maxStretch}{
    type=greek,
    name={\ensuremath{\gls{stretch}_{1}}},
    description={Largest eigenvalue of the stretch tensor},
    unit={\si{\pascal}}
}

%% file: tex/header.tex
\begin{frontmatter}

    \title{%
        \ManuscriptTitle
    }

    \author[bidmc,equal]{Felipe Ramirez-Velandia}

    \author[unesp-bauru,equal]{Iago L. Oliveira}

    \author[bidmc]{Naveen Arunachalam Sakthiyendran}

    \author[bidmc]{Emmanuel O. Mensah}

    \author[ucd]{Philip Cardiff}

    \author[hiae]{Rafael T. Tatit}

    \author[hiae]{Carlos E. Baccin}

    \author[unesp-ilha]{José Luiz Gasche}

    \author[bidmc]{Christopher S. Ogilvy}

    \fntext[equal]{Authors contributed equally to this work.}

    \address[bidmc]{%
        Department of Neurosurgery, Beth Israel Deaconess Medical Center, %
        Harvard Medical School%
    }

    \address[unesp-bauru]{%
        São Paulo State University (UNESP), School of Engineering, Bauru, SP,
        Brazil%
    }

    \address[unesp-ilha]{%
        São Paulo State University (UNESP), School of Engineering, Ilha
        Solteira, SP, Brazil%
    }

    \address[ucd]{%
        School of Mechanical and Materials Engineering, University College %
        Dublin (UCD), Dublin, Ireland%
    }

    \address[hiae]{%
        Interventional Neuroradiology, Hospital Beneficência Portuguesa de São
        Paulo, São Paulo, Brazil%
    }

\begin{abstract}
    \textbf{Background and Objectives:} Residual \glspl{ia} following
    microsurgical clipping may remain susceptible to growth or rupture. Herein,
    we evaluated regional hemodynamics and wall mechanics in patients with
    clipped aneurysm remnants.

    \noindent\textbf{Methods:} A \gls{1wfsi} strategy was used to incorporate
    pulsatile flow, heterogenous wall thickness, hyperelastic vessel wall, and
    a locally increased stiffness at the clip attachment site. \Gls{tawss}
    (\glsxtrshort{tawss}), \gls{osi} (\glsxtrshort{osi}), and peak-systolic
    maximum principal Cauchy stress ($\gls{maxPrincipalCauchyStress}$) were
    calculated. Stress was evaluated on luminal and adventitial surfaces. For
    regional analysis, the clip-attachment site, residual aneurysm sac, and
    proximal parent artery were defined as separate patches. Surface-averaged
    \glsxtrshort{tawss} and \glsxtrshort{osi} and the 99th percentile of
    maximum principal stress were calculated for each region.

    \noindent\textbf{Results:} Six residual \glspl{ia} were analyzed (3
    \glsxtrshort{mca} and 3 \glsxtrshort{ica}). The clip-adjacent region
    demonstrated the highest mean \glsxtrshort{tawss} (\SI{8.68}{\pascal}),
    compared with the residual aneurysm sac (\SI{7.55}{\pascal}) and proximal
    parent artery (\SI{7.07}{\pascal}); \glsxtrshort{tawss} was higher at the
    clip contour than within the residual sac in five of six cases. Mean
    \glsxtrshort{osi} was highest within the residual sac (\num{0.0333}),
    followed by the clip region (\num{0.0302}) and proximal parent artery
    (\num{0.0230}). For all cases, the luminal clip region demonstrated the
    highest peak principal stress, exceeding the residual aneurysm and proximal
    parent artery by \SI{37.8}{\percent} and \SI{34.8}{\percent}, respectively.
    Clip-region principal stress was greater in \glsxtrshort{mca} aneurysms
    than in \glsxtrshort{ica} aneurysms. In the single \glsxtrshort{mca}
    aneurysm with pre-clipping imaging, peak principal stress at the
    clip-adjacent region increased from \SI{0.39}{\mega\pascal} before clipping
    to \SI{1.01}{\mega\pascal} after clipping (\SI{150}{\percent} increase).

    \noindent\textbf{Conclusions:} \Glsxtrshort{tawss} and principal
    peak-stress were higher in the clip-adjacent segment when compared to the
    sac and proximal parent vessel, suggesting biomechanical differences in
    this patch that need further validation to determine associations with
    subsequent aneurysm growth or rupture.
\end{abstract}



    \begin{keyword}
        Clipping \sep %
        Internal Carotid Artery \sep %
        Middle Cerebral Artery \sep %
        Principal Cauchy Stress \sep %
        Residual Aneurysm \sep %
        Wall shear stress
    \end{keyword}

\end{frontmatter}

%% file: tex/introduction.tex
\section{Introduction} \label{sec:introduction}

    Surgical clipping remains a fundamental treatment modality for intracranial
    aneurysms, with its modern use dating back to the first clip occlusion by
    Dandy in 1937 \citep{Kretzer2010}. Clipping provides immediate and durable
    obliteration of the aneurysm neck with a low likelihood of recurrence, with
    reported annual incidence rates ranging from \SI{0.26}{\percent} to
    \SI{0.53}{\percent} \citep{Brown2017,Tsutsumi2001,Wermer2005}. Complete
    aneurysm occlusion via clipping may be technically challenging in the
    setting of complex aneurysm anatomy, broad necks, or unfavorable
    relationships with adjacent vessels, resulting in residual aneurysms that
    may be amenable to subsequent endovascular treatment \citep{Choudhri2013}.
    Indeed, residual aneurysm filling from an incompletely occluded neck and
    larger aneurysm have been associated with aneurysm growth during follow up
    \citep{Brown2017,Marbacher2018}. These observations, together with
    meta-analytic evidence of de novo aneurysm formation following clipping
    during long-term follow-up, highlight the potential contribution of altered
    hemodynamic stressors to aneurysm development and progression
    \citep{Spiessberger2019}.

    Elevated wall shear stress within the residual aneurysm neck has been
    associated with an increased propensity for recanalization following
    partial coiling of intracranial aneurysm \citep{Luo2011}. These findings
    provide a foundation for further investigating the hemodynamic environment
    of residual aneurysms following surgical clipping, where regional flow
    patterns and their relationship to the clip site remain an important area
    of attention. An exploratory surface-based analysis of a residual aneurysm
    following clipping demonstrated elevated wall shear stress adjacent to the
    surgical clip site; however, these computational models used rigid-wall
    simulations that do not fully capture the complex mechanical interface and
    dynamic wall behavior created by clip application \citep{Ogilvy2024}. With
    advances in computational modeling, the flow velocity and pressure fields
    can be coupled with vessel wall mechanics to account for wall elasticity
    and deformation, providing a more physiologically realistic representation
    of the local hemodynamic and tissue stress environment.

    In this work, we sought to analyze regional surface differences between the
    clip site and other regions of the residual aneurysm to better understand
    their potential implications for the natural history of these remnants,
    using numerical simulation results of the \gls{fsi} between blood flow and
    wall motion. To this end, we have employed experimental data on the
    mechanical properties of intracranial aneurysm tissue and proposed a model
    of their wall on contact with the clip.

%% file: tex/methodology/methodology-short.tex
\section{Methods} \label{sec:numericalMethodology}

\subsection{Images Extraction and Segmentation}
\label{sec:medicalImagesRt2}

\begin{figure}[!htb]
        \caption{
            Three-dimensional reconstructions of six residual aneurysm cases
            used in this study, with three in the \gls{ica} and three in the
            \gls{mca}.
        }

        \includegraphics[%
            width=\textwidth
        ]   {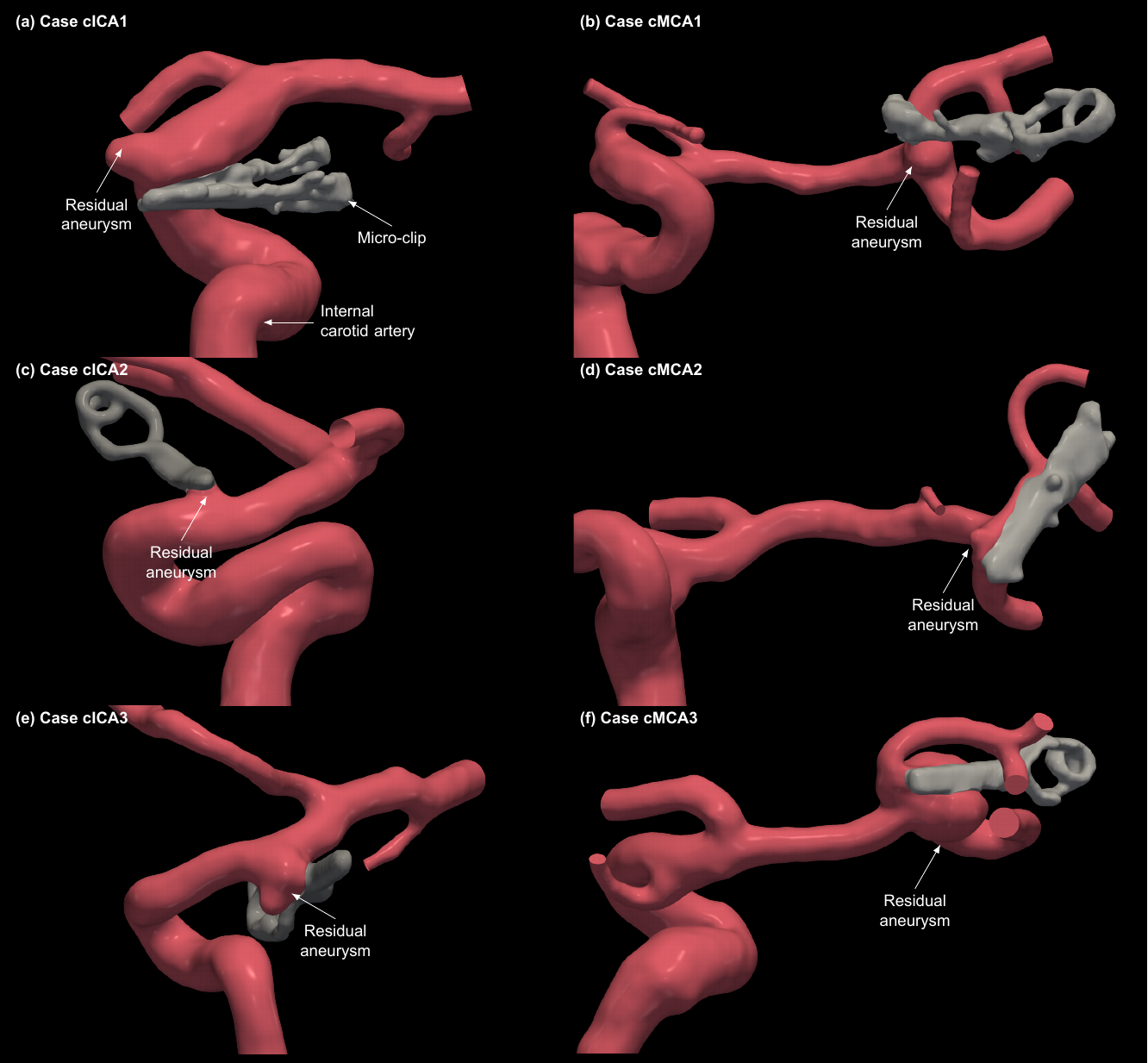}

        \source{%
            prepared by the author%
        }
        \label{fig:rt2Geometries}
    \end{figure}

    We selected micro-clipped \gls{mca} and \gls{ica} aneurysms with residual
    filling on \gls{dsa}. Images were provided through collaborative
    partnerships at two academic neurovascular institutions and were processed
    using the \gls{vmtk} tool. A specific procedure was developed to extract
    the vessel surface model, excluding the clip surface region. The cases are
    shown in \cref{fig:rt2Geometries}, where the pink structures represent the
    vascular tree with the residual aneurysms, and the gray surfaces represent
    the clip surface models. The resulting models were then used to create the
    computational domain for the numerical simulations. 

\subsection{%
    Fluid-solid Interaction Modeling, Computational Simulations and
    Clipped-region Tissue Modeling%
}

\begin{figure}[!b]
        \centering
        \caption{
            (\subref{subfig:icaAneurysmFsiDomain}) Schematic two-dimensional
            representation of a typical modeling applied to the flow in
            \glspl{ia} with typical \glspl{bc};
            (\subref{subfig:flowRateAndPressureProfiles}) blood flow rate
            waveform that will be used at the inlet for older adults and
            pressure applied at the outlets. The blood flow rate, corresponding
            to the flow pulse from the beginning of systole until the end of
            the diastole, was obtained by multiplying the normalized flow rate
            reported by \citet{Hoi2010}, for older adults, by the mean blood flow
            rate in the respective \gls{ia} parent artery reported by
            \citet{Zarrinkoob2015} (time axis normalized by the cardiac period,
            $\gls{cardiacPeriod} = \SI{0.94}{\second}$ of each profile).
        }
        \begin{subfigure}[b]{0.50\textwidth}
            \centering
            \caption{}
            \includegraphics[%
                width=\linewidth
            ]   {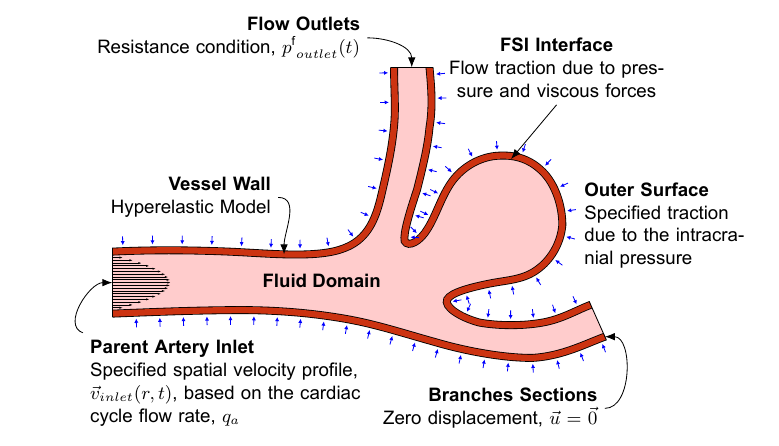}

            \label{subfig:icaAneurysmFsiDomain}
        \end{subfigure}%
        \begin{subfigure}[b]{0.40\textwidth}
            \centering
            \caption{}
            \includegraphics[%
                width=\linewidth
            ]   {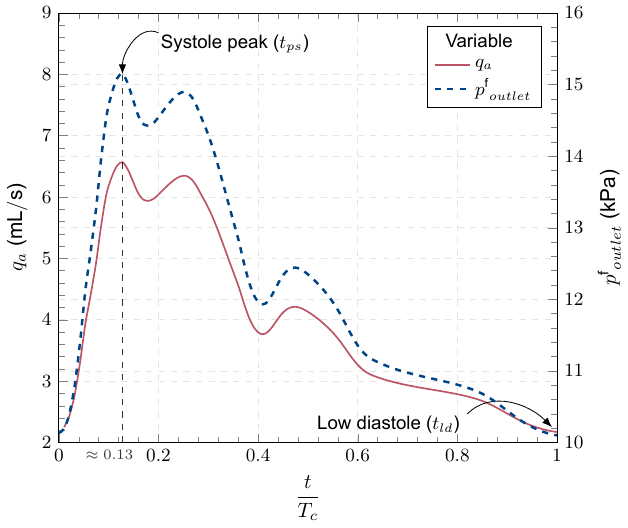}

            \label{subfig:flowRateAndPressureProfiles}
        \end{subfigure}

        \label{fig:boundaryConditions}
    \end{figure}

\begin{figure}[!t]
        \caption{%
            Examples of surface models of three patient-specific cases included
            in the study with the heterogeneous field of the elastic constant
            $c_{20}$ of the Yeoh constitutive model indicating a stiffer region
            where the clips were attached to the vessel for cases (a)
            \gls{case1}, (b) \gls{case5} and (c) \gls{case7} with a plot that
            shows how the elastic constant varies linearly with the distance
            inside the micro-clipped region between the points A and B
            indicated in the model of case \gls{case7}. The elastic constant
            variation was designed to vary linearly with the distance from the
            contour where the clip was attached to the vessel surface.
            Consequently, the resulting field increases linearly from the
            aneurysmal value of $c_{20}$ (\SI{6.8}{\mega\pascal}) to double
            that value. This linear variation of the elastic constants was
            modeled based on the clip’s interaction with the vessel wall, as it
            does not exert a uniform force across its placement location.
        }

        \includegraphics[%
            width=\textwidth
        ]   {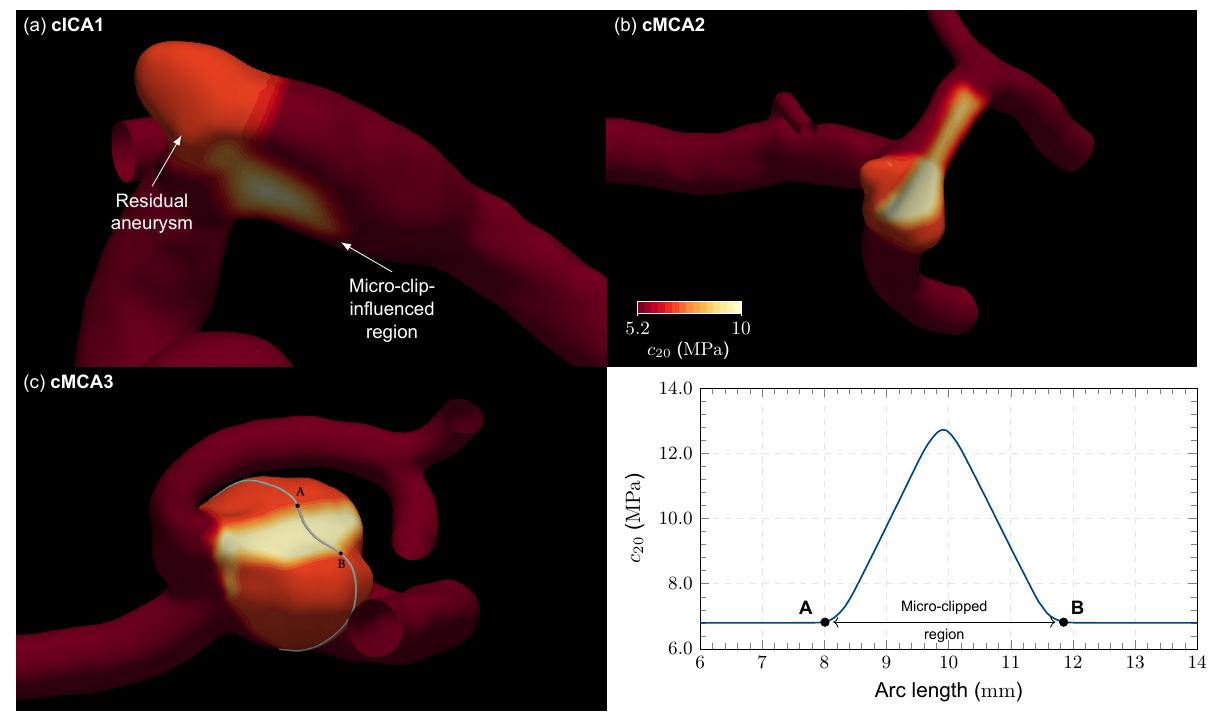}

        \source{%
            prepared by the author%
        }
        \label{fig:wallTissueModel}
    \end{figure}

    A \gls{1wfsi} strategy was used to numerically solve for the interaction
    between the blood flow and the solid wall motion \citep{Hirschhorn2020}.
    A summary of the boundary conditions for the pulsatile simulations are
    given in  \ref{fig:boundaryConditions}. Vascular wall thickness and Yeoh
    hyperelastic material properties were assigned using a heterogeneous model
    that distinguished the arterial branches from the aneurysm sac
    \citep{Oliveira2022}. The thickness and elastic constant fields of the
    aneurysm sac were adjusted to reflect the influence of underlying abnormal
    hemodynamics, including both the \gls{tawss} and the \gls{osi}
    \citep{Oliveira2023}. To represent clip attachment, the material constants
    in the corresponding vessel wall regions were increased using a spatially
    varying stiffness field (see \cref{fig:wallTissueModel}). Detailed
    \gls{fsi} modeling, parameter assignments, calculation, and implementation
    are provided in Supplementary Digital Content 1.

\subsection{Hemodynamic and Mechanical Metrics}

    \gls{tawss} was computed as a time-average of the local \gls{wss} over the
    cardiac cycle, whereas \gls{osi} measures how much the \gls{wss} vector
    changes over the cardiac cycle. Regarding the tissue wall motion, we
    investigated the largest principal Cauchy stress ﬁeld,
    \gls{maxPrincipalCauchyStress}. The Cauchy stress measures the local
    maximal normal stress level inside the tissue wall.

\subsection{Data Analysis}

\begin{figure}[!htb]
        \caption{
            Example of the sub-region definition used to compute the
            representative values of hemodynamics variables, stress and
            stretch: the region where the clip was attached, the residual or
            recurrent aneurysm, and the proximal parent artery region
            surrounding the aneurysm.
        }

        \includegraphics[%
            width=0.5\textwidth
        ]   {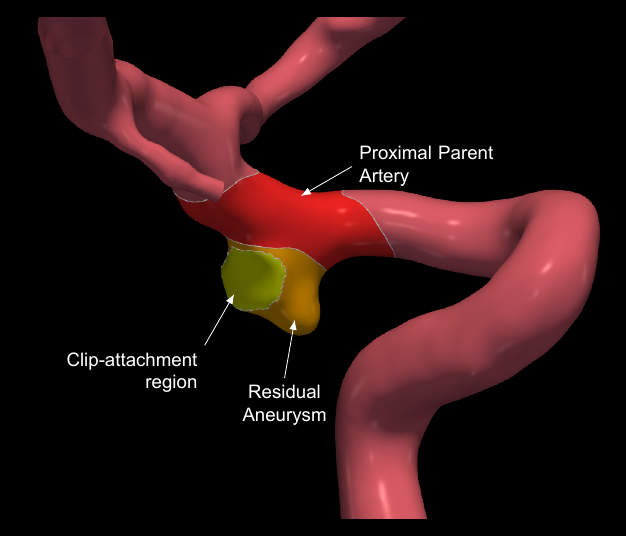}

        \source{%
            prepared by the author%
        }
        \label{fig:subregionsForAnalysis}
    \end{figure}

    We computed the stress field over three patches of the luminal and
    adventitial surfaces: the area where the clip was attached, the residual
    aneurysm patch, and the proximal parent artery patch (extending
    \SI{3}{\milli\meter} from the residual neck;
    \cref{fig:subregionsForAnalysis}). Then, we calculated the 99th percentile
    of the stress field at each of the defined patches. The 99th percentile was
    used instead of their absolute maximum due to possible mesh-induced
    differences on the absolute maximum.

%% file: tex/results/results.tex
\section{Results} \label{sec:results}

\subsection*{Cases Description}

\begin{figure}[!htb]
        \caption{%
            \textbf{cMCA1.} A 59-year-old gentleman who presented with a
            \gls{sah} secondary to a ruptured left \glsxtrshort{mca} aneurysm
            measuring \SI{3.17}{\milli\meter} (a) underwent coil embolization,
            achieving a Raymond-Roy II occlusion (b), followed by clipping 8
            days later. Due to evidence of a residual aneurysm measuring
            \SI{2}{\milli\meter} on \glsxtrshort{dsa} performed at angiographic
            follow-up 3 years later (blue arrow, c), pipeline embolization was
            performed 3 months later, with the device extending from the
            inferior division of the left M2 segment into the M1 segment. No
            residual aneurysm filling was observed on the final angiographic
            run after device deployment (d). At 6-month follow-up, the patient
            was asymptomatic with full neurological recovery. \textbf{cMCA3.} A
            67-year-old female with a remote history of left \glsxtrshort{mca}
            aneurysm treated with surgical clipping, with an incidental
            residual identified on surveillance imaging. Due to artifact on
            MRA, \glsxtrshort{dsa} was performed, demonstrating a \num{6}
            $\times$ \SI{3}{\milli\meter} residual aneurysm (e). Ten months
            later, she underwent stent-assisted coiling with two Neuroform
            Atlas stents in a Y configuration, with one stent extending into
            the superior division and the other into the inferior division of
            the \glsxtrshort{mca} (f; red arrows), achieving immediate
            Raymond-Roy III occlusion (g). Subsequent angiographic follow-up at
            \num{2} and \num{4} years (h) demonstrated stable residual filling
            of the aneurysm dome.
        }

        \includegraphics[%
            width=\textwidth
        ]   {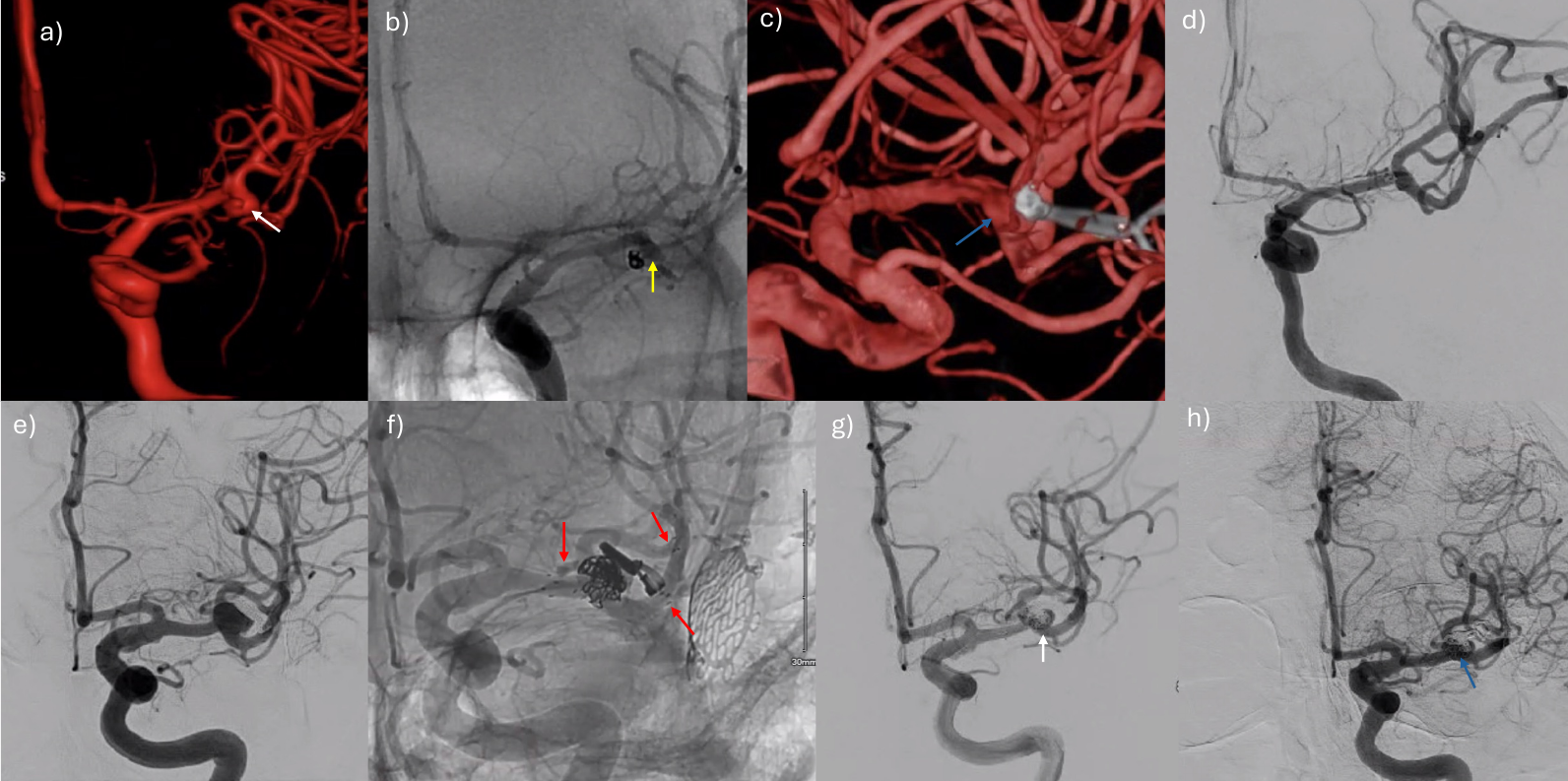}

        \label{fig:casesCTs}
    \end{figure}

    The analysis included six aneurysms: three in the \glsxtrshort{ica} (two in
    the PCom segment and one in the ophthalmic segment) and three at the
    \glsxtrshort{mca} bifurcation. Patients ranged in age from
    36 to 76 years, and four were female
    (\cref{tab:demographicCharacteristics}). The mean aneurysm volume was
    \SI{40.9}{\cubic\milli\meter} (range:
    \SIrange{5.9}{157.3}{\cubic\milli\meter}), with mean volumes of
    \SI{57.7}{\cubic\milli\meter} for \glsxtrshort{mca} aneurysms and
    \SI{24.1}{\cubic\milli\meter} for \glsxtrshort{ica} aneurysms. Four
    aneurysms underwent treatment of the residual sac: \gls{case1} and
    \gls{case2bp} were treated with pipeline embolization, \gls{case3} was
    treated with a flow diverter extending into the inferior division of the M2
    (\cref{fig:casesCTs}a--d), and the cMCA3 aneurysm (the largest in the case
    series; \SI{157.3}{\cubic\milli\meter}) underwent stent-assisted coiling in
    a Y configuration (\cref{fig:casesCTs}e--h).

    \begin{table}[!h]
        \centering
        \caption{%
            Demographic, aneurysm and treatment characteristics within the %
            cases selected.%
        }
        \begin{tabular}{l c c c l c c l}
            \toprule
            Case & %
            Age & %
            Gender & %
            Side & %
            Location & %
            \shortstack{Aneurysm\\volume (\si{\cubic\milli\meter})} & %
            \shortstack{Treatment\\of residual} & %
            \shortstack{Type of\\retreatment} \\
            \midrule
            cICA1 & 76   & M    & R    & PCom        & 32.9  & Yes  & FD (PED) \\
            cICA2 & 38   & F    & L    & Ophthalmic  & 6.7   & No   & --       \\
            cICA3 & 36   & F    & R    & PCom        & 32.6  & Yes  & FD (PED) \\
            cMCA1 & 59   & M    & L    & Bifurcation & 9.8   & Yes  & FD (PED) \\
            cMCA2 & 69   & F    & L    & Bifurcation & 5.9   & No   & --       \\
            cMCA3 & 67   & F    & L    & Bifurcation & 157.3 & Yes  & SAC      \\
            \midrule
            Mean  & 57.5 & --   & --   & --          & 40.9  & --   & --       \\
            \bottomrule
        \end{tabular}
        \label{tab:demographicCharacteristics}
    \end{table}

\subsection*{Hemodynamics and Wall Mechanics Description}

\begin{figure}[!t]
        \caption{%
            \Gls{tawss} at the lumen (inner surface) of the vessel walls for
            all cases analyzed. The red contour marks the boundary of the
            clip-attachment region.
        }

        \includegraphics[%
            width=0.6\textwidth
        ]   {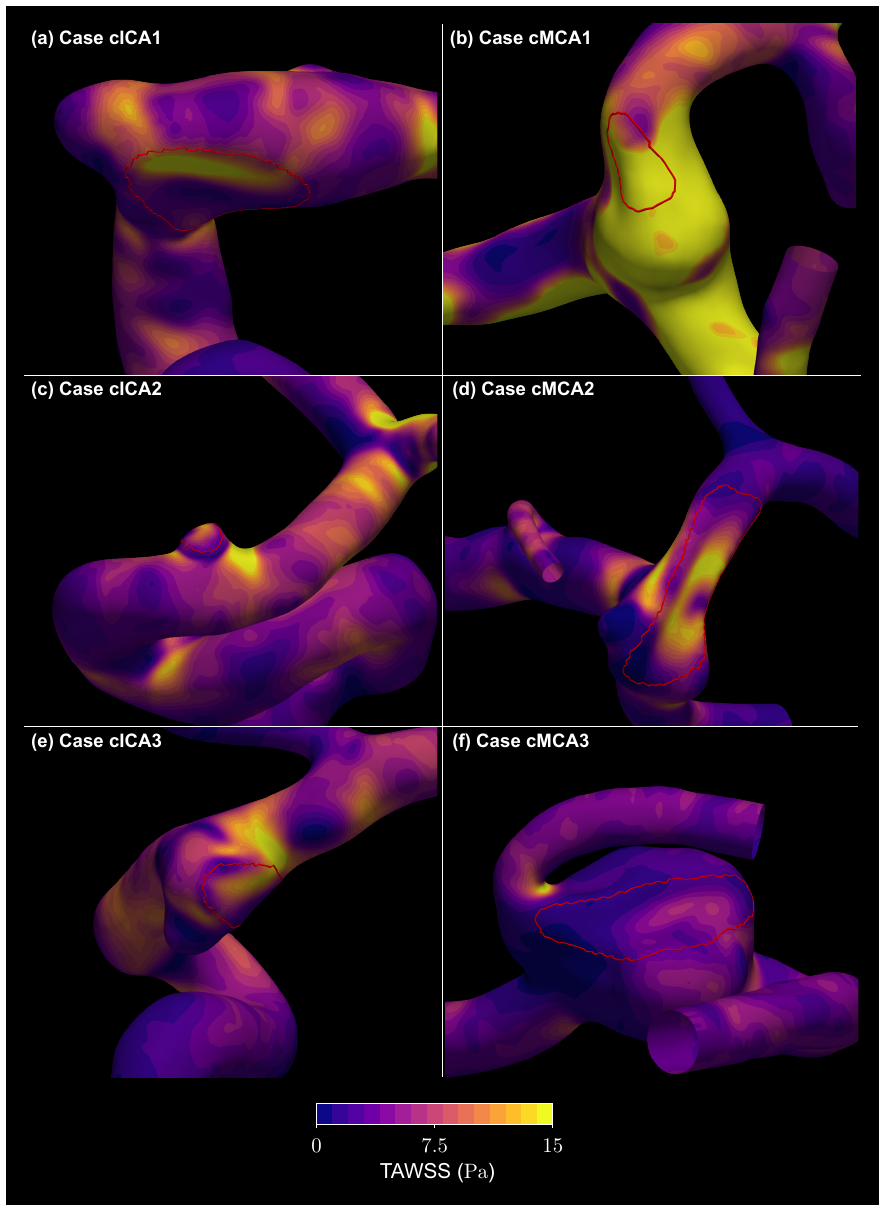}

        \label{fig:TAWSS}
    \end{figure}

    For the \gls{tawss} fields, inter-case variability in magnitude was noted
    among the cases at \gls{mca}, whereas for the \gls{ica} cases, the fields
    were relatively similar (see \cref{fig:TAWSS}). Case \gls{case3} exhibited
    exceptionally elevated \gls{tawss} across all patches, reaching peak values
    of \SI{22.96}{\pascal} in the aneurysmal region and \SI{22.26}{\pascal}
    along the clip region (see \cref{tab:casesHemodynamics}). In contrast,
    cases \gls{case5} and \gls{case7} demonstrated relatively smaller values of
    \gls{tawss} over the residual sac. Notably, in five of the six evaluated
    cases (excluding \gls{case3}), the clip contour region exhibited higher
    surface-averaged \gls{tawss} than the residual aneurysmal sac region.
    Across all patient-specific residual cases, the highest mean \gls{tawss}
    was observed in the immediate vicinity of the clip contour
    (\SI{8.68}{\pascal}), followed by the residual aneurysmal region
    (\SI{7.55}{\pascal}) and the proximal parent vessel (\SI{7.07}{\pascal}).
    The mean surface-average \gls{osi} was the highest within the residual
    aneurysmal region (\num{0.0333}) and the clip contour region
    (\num{0.0302}), whereas the proximal parent vessel exhibited lower
    \gls{osi} (\num{0.0230}). Cases \gls{case1} and \gls{case7} displayed
    elevated directional flow disturbances, with \gls{osi} in the clip contour
    region reaching \num{0.0609} and \num{0.0914}, respectively.

    \begin{table}[!htb]
        \centering
        \caption{%
            Hemodynamic metrics (\gls{tawss} and \gls{osi}) evaluated across
            different anatomical patches for each case.
        }
        \begin{tabularx}{\textwidth}{Xcccccc}
            \toprule
            &   \multicolumn{3}{c}{\textbf{TAWSS (\si{\pascal})}}
            &   \multicolumn{3}{c}{\textbf{OSI}} \\
                \cmidrule(lr){2-4}
                \cmidrule(lr){5-7}
                \textbf{Case}
            &   \parbox{2cm}{\centering\small Aneurysmal Region}
            &   \parbox{2cm}{\centering\small Clip Region}
            &   \parbox{2cm}{\centering\small Proximal Artery}
            &   \parbox{2cm}{\centering\small Aneurysmal Region}
            &   \parbox{2cm}{\centering\small Clip Region}
            &   \parbox{2cm}{\centering\small Proximal Artery} \\
            \midrule
                \gls{case1bp}  &  7.32 &  6.36 &  7.06 & 0.0239 & 0.0077 & 0.0037 \\
                \gls{case1} &  4.87 &  6.95 &  5.76 & 0.0709 & 0.0609 & 0.0380 \\
                \gls{case2bp}  &  4.78 &  6.45 &  5.30 & 0.0133 & 0.0053 & 0.0058 \\
                \gls{case3} & 22.96 & 22.26 & 16.89 & 0.0149 & 0.0069 & 0.0247 \\
                \gls{case5} &  2.69 &  7.04 &  4.88 & 0.0172 & 0.0090 & 0.0108 \\
                \gls{case7} &  2.71 &  3.04 &  2.54 & 0.0596 & 0.0914 & 0.0549 \\
            \cmidrule(lr){1-7}
                {Mean}
            &   {7.55}
            &   {8.68}
            &   {7.07}
            &   {0.0333}
            &   {0.0302}
            &   {0.0230} \\
            \bottomrule
        \end{tabularx}
        \label{tab:casesHemodynamics}
    \end{table}

\begin{figure}[!htb]
        \caption{%
            Maximum principal stress, \gls{maxPrincipalCauchyStress}, at the
            lumen (inner surface) and ablumen (outer surface) of the vessel
            walls for all cases analyzed. The red contour marks the boundary of
            the clip-attachment region.
        }

        \includegraphics[%
            width=\textwidth
        ]   {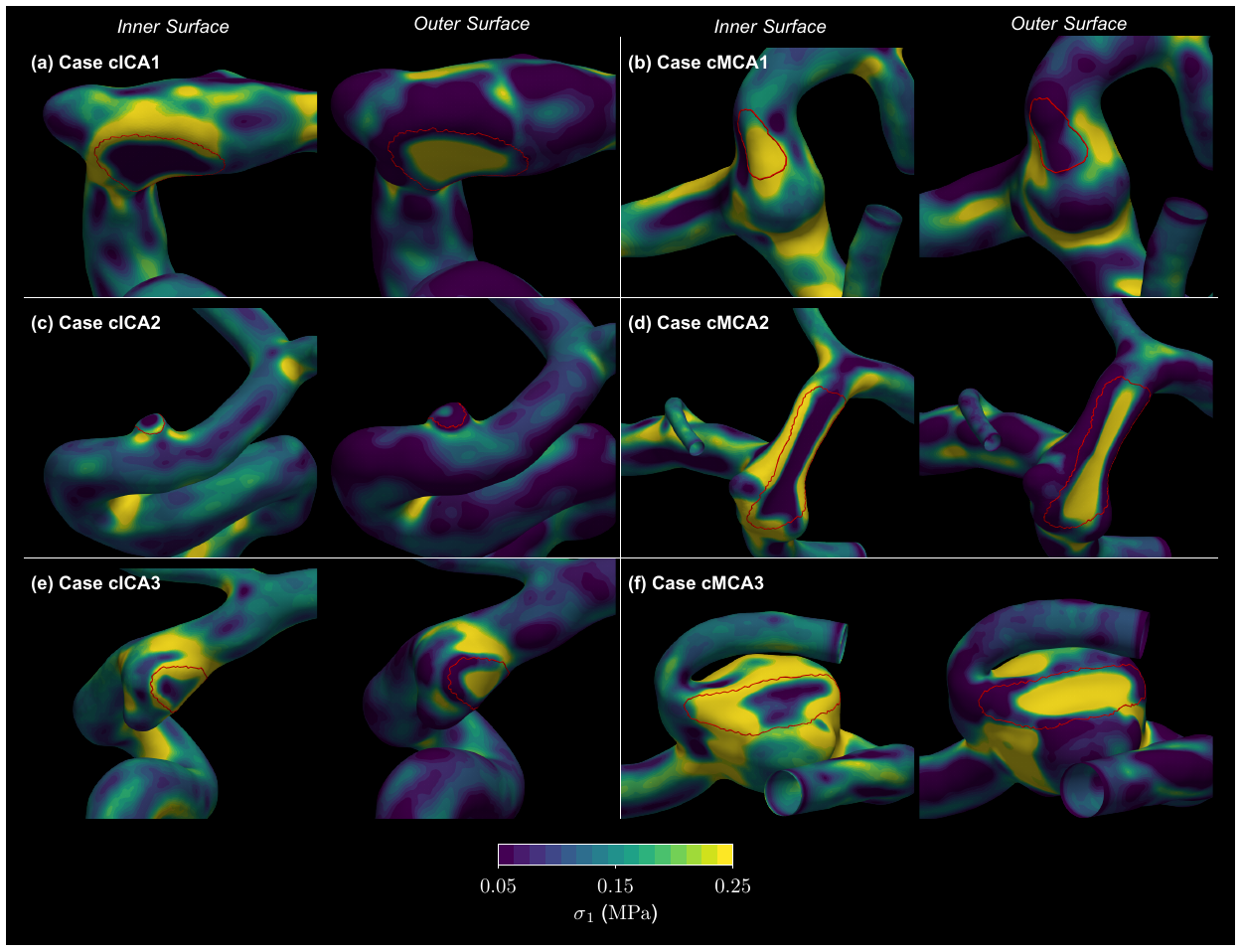}

        \label{fig:stressMax}
    \end{figure}

\begin{figure}[!htb]
        \caption{%
            Distributions of the maximum principal stress,
            \gls{maxPrincipalCauchyStress}, at each of the surface subdivisions
            for all cases segregated by aneurysm location on the vessel (a)
            lumen surface (inner surface), (b) ablumen surface (outer surface),
            and (c) the interior of the tissue wall.
        }

        \includegraphics[%
            width=\textwidth
        ]   {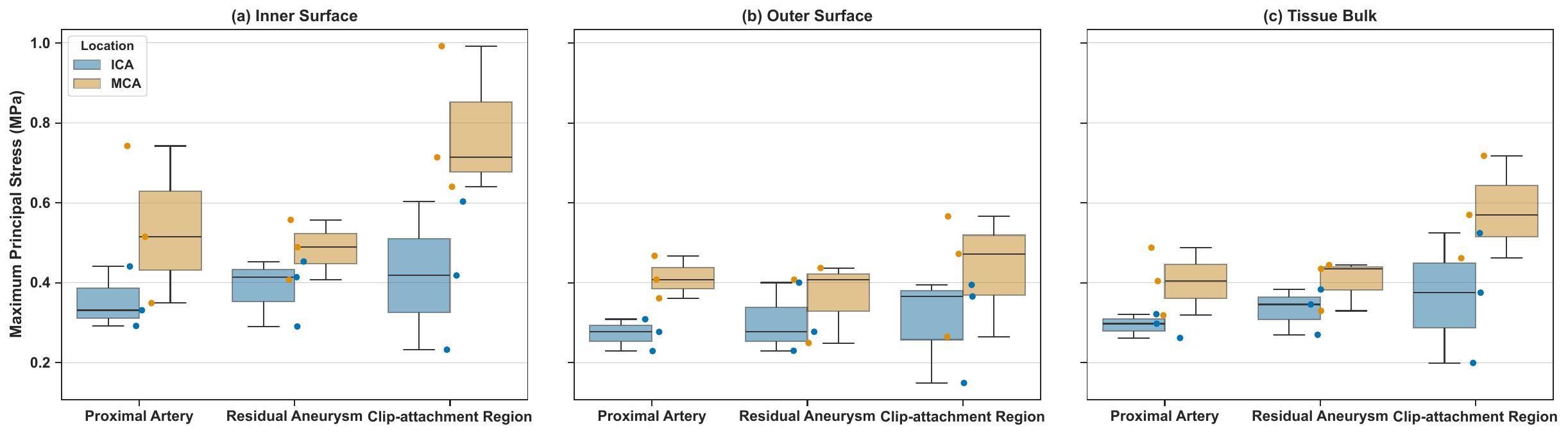}

        \label{fig:stressMaxPlots}
    \end{figure}

    The maximum principal stress, \gls{maxPrincipalCauchyStress}, at peak
    systole across all cases can be seen in \cref{fig:stressMax}. Within the
    clipped region the inner portions of this patch shows lower values on the
    inner surface compared to the outer surface (aside from case \gls{case3}).
    Nevertheless, the peak \gls{maxPrincipalCauchyStress} values were
    concentrated primarily on the luminal surface, producing a marked
    transmural stress gradient across the wall thickness. Quantitatively, the
    luminal surface of the clipped region exhibited the highest principal
    stress across all cases, as can be seen in \cref{fig:stressMaxPlots}a. On
    average, the maximum peak systolic \gls{maxPrincipalCauchyStress} on the
    luminal clip patch exceeded that of the residual aneurysmal region and the
    proximal parent vessel by \SI{37.8}{\percent} and \SI{34.8}{\percent},
    respectively. Conversely, differences between the residual aneurysmal patch
    and the proximal parent vessel remained smaller (on average,
    \SI{2.2}{\percent} smaller on the aneurysmal region. On the outer
    adventitial surface, these inter-patch stress discrepancies were
    attenuated, with the maximum difference recorded between the clip region
    and the aneurysmal region (by \SI{10.6}{\percent} being larger on the clip
    region).

    Subgroup comparisons also highlighted an anatomical dependence: maximum
    principal stress along the luminal surface of the clipped region was
    consistently elevated in \gls{mca} aneurysms compared to other
    locations. Mechanistically, this elevation aligns with the bifurcation
    geometry characteristic of MCA aneurysms. Direct inflow jet impingement
    from the primary parent trunk onto or adjacent to the clipped neck
    construct drives higher fluid-induced momentum transfer, thereby elevating
    the underlying stress within the wall tissue relative to adjacent
    non-impinged vessel segments.

\subsection*{Case Study: Wall Mechanics Before and After Clipping}

\begin{figure}[!htb]
        \caption{%
            Maximum principal stress at the lumen (inner surface) and ablumen
            (outer surface) of the vessel walls for case cMCA2 prior to
            clipping (a) and post microsurgical clipping (b). The comparison
            reveals a drastic change in the \gls{maxPrincipalCauchyStress}
            field between the original aneurysm surface and its post-clipping
            residual. The original aneurysm was characterized by relatively
            high \gls{maxPrincipalCauchyStress} across its surface, likely due
            to blood flow impingement in the region where the aneurysm grew. In
            the pre-clipping aneurysmal region, the maximum
            \gls{maxPrincipalCauchyStress} was \SI{0.388}{\mega\pascal}, with a
            surface-lumen average of \SI{0.20}{\mega\pascal} where the largest
            stress levels occurred. After clipping, the maximum
            \gls{maxPrincipalCauchyStress} in this residual region slightly
            decreased to \SI{0.201}{\mega\pascal}, with a surface average of
            \SI{0.186}{\mega\pascal}. Therefore, the overall stress
            distribution in this specific region did not alter significantly.
            However, the clip region itself exhibited the highest maximum
            \gls{maxPrincipalCauchyStress} among all modeled cases (\SI{\sim
            1.01}{\mega\pascal}). Comparing the pre- and post-clipping states,
            this corresponds to an increase of \SI{150}{\percent} in peak
            stress. This case highlights the dramatic mechanical impact that
            surgical clip placement can exert on the surrounding arterial
            tissue.
        }

        \includegraphics[%
            width=0.9\textwidth
        ]   {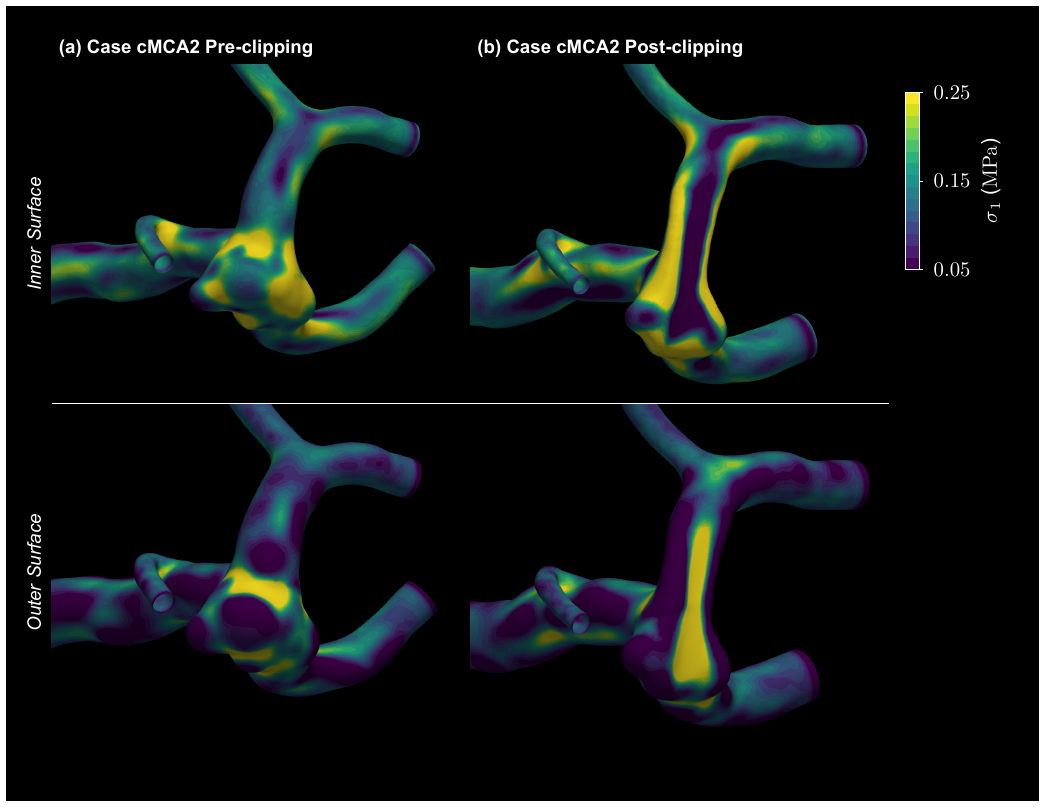}

        \label{fig:stressMaxCase5}
    \end{figure}

    For case \gls{case5} specifically, an examination image prior to
    microsurgical clipping was available. Prior to clipping, case \gls{case5}
    featured a multi-lobular aneurysm at the \gls{mca}. The results for
    \gls{maxPrincipalCauchyStress} are shown in \cref{fig:stressMaxCase5}.

%% file: tex/discussions/discussions.tex
\section{Discussion}
\label{sec:discussion}

    In this patient-specific, one-way fluid–structure interaction analysis of
    six residual intracranial aneurysms after microsurgical clipping,
    mechanical loading preferentially localized to the wall immediately
    adjacent to the clip. The clip-contour region had the highest mean
    \gls{tawss}, compared with the residual aneurysm sac and proximal parent
    artery. In five of the cases, \gls{tawss} was higher along the clip contour
    than over the residual sac. Mean \gls{osi} was greatest within the residual
    sac but remained elevated at the clip contour relative to the proximal
    parent artery. The solid-mechanical analysis demonstrated a corresponding
    concentration of the largest principal Cauchy stress at the clip-attachment
    region at peak systole. Although surface-average \gls{tawss} varied
    substantially among cases (particularly among \gls{mca} aneurysms) the
    relative localization of abnormal loading to the treated neck was
    recurrent. These findings identify the clip-adjacent wall as a mechanically
    distinct region in which altered surface hemodynamics and elevated
    intramural stress might coexist. However, these findings should be
    interpreted as a mechanistic observation rather than evidence that this
    region will necessarily enlarge or rupture.

    \Gls{wss} is a tangential tractional force exerted by blood flow on the
    luminal surface and is primarily relevant as a stimulus for endothelial
    dysfunction and vascular remodeling. Mechanical failure, by contrast,
    occurs when stress within the wall exceeds the local strength of the
    tissue. The largest principal Cauchy stress is therefore more directly
    related to tensile loading of soft vascular tissue than surface \gls{wss} or
    shear-based solid metrics such as von Mises stress, although it cannot
    establish a failure margin in the absence of patient-specific wall strength
    data \citep{Costalat2011}. In this respect, the present analysis sits
    within an established finite-element tradition that uses peak intramural
    wall stress as a computational surrogate for rupture risk, in which it is
    the ratio of local stress to local wall strength that defines the margin of
    failure \citep{Sanchez2013}.

    By demonstrating that elevated surface shear near the clip was accompanied
    by concentration of principal stress within the adjacent wall, the present
    study extends prior rigid-wall analysis of treated aneurysm remnants, which
    characterize the local flow disturbance but not the resulting tissue
    response \citep{Ogilvy2024}. This distinction is particularly important as
    low \gls{wss} has been observed in slowly circulating regions of aneurysm
    sacs and associated with inflammatory-cell infiltration and degenerative
    wall remodeling, whereas high \gls{wss} and adverse spatial \gls{wss}
    gradients have been implicated in aneurysm initiation and remodeling at
    bifurcation apices and concentrated inflow zones
    \citep{Shojima2004,Boussel2008,Meng2007,Metaxa2010}. Within this framework,
    the patterns observed in our study is most consistent with focal inflow
    impingement at the residual neck: \gls{tawss} was greatest near the clip,
    whereas \gls{osi} was relatively elevated across both the clip contour and
    residual sac, suggesting that concentrated inflow at the treated neck
    coexisted with more disturbed and directionally variable flow within the
    remnant. These findings emphasize the spatial organization of the
    post-clipping flow field rather than a single universally adverse \gls{wss}
    threshold.

    Aneurysm tissue varies in thickness, collagen organization, mural-cell
    density, inflammation, and mechanical strength; therefore, the region of
    greatest stress is not necessarily closest to failure
    \citep{Kataoka1999,Frosen2004,Robertson2015}. Nevertheless, a residual neck
    may combine persistent abnormal flow, preexisting wall disease, and
    local changes in wall stiffness due to clip placement. This convergence is
    consistent with combined analyses of hemodynamics and wall mechanics at
    rupture sites, which indicate that wall vulnerability is determined jointly
    by the local flow environment and the mechanical state of the tissue rather
    than by either in isolation, precisely the coupling that a fluid–structure
    interaction formulation is designed to capture \citep{Cebral2015}.
    Differences in parent-vessel geometry, inflow orientation, wall properties,
    and a mechanical stress imposed by the clip may, therefore, produce
    distinct mechanical environments among similarly sized remnants.

    In particular, the higher maximum principal stress observed along the
    luminal surface of the clipped region in \gls{mca} cases may reflect the
    influence of bifurcation geometry on local hemodynamic loading
    \citep{Guo2023}. In a study by \citet{Torii2009}, \gls{fsi} modeling of two
    unruptured aneurysms at the \gls{mca} bifurcation was compared with that of
    a standard \gls{mca} bifurcation, demonstrating that flow impingement and
    arterial geometry influence the distribution of hemodynamic forces. In
    another case-control study by \citep{Zimny2021}, 38 patients with \gls{mca}
    aneurysms were compared with 39 non-aneurysmal controls, finding a higher
    \gls{wss} gradient in the aneurysm subgroup and higher \gls{wss} values at
    the bifurcation apices. \citet{Valencia2013} mapped the principal stress
    during systole and found the highest stress zone at the neck, which
    coincided with regions of high deformation in the modeled case. A
    comparable phenomenon has been observed after incomplete coiling, in which
    elevated \gls{wss} and velocity at the remnant neck localized to sites of
    subsequent recanalization \citep{Luo2011,Ries2007}. Both clipped and coiled
    remnants remain exposed to persistent inflow, but clipping adds a stiffer
    wall segment. The present findings therefore extend the residual-neck
    concept beyond hemodynamics by identifying clip-adjacent intramural stress,
    which is not captured by remnant size alone.

    Placing our computed stress levels in the context of tissue failure
    mechanics requires comparison with experimental wall-strength data.
    \citet{Robertson2015} measured the ultimate tensile (Cauchy) stress of
    human intracranial aneurysm tissue, reporting an overall cohort mean of
    \SI{1.39}{\mega\pascal}. However, their work highlights marked material
    heterogeneity, categorizing specimens into \enquote{low-strength}
    (\SI{0.68(0.08)}{\mega\pascal}) and \enquote{high-strength}
    (\SI{1.60(0.36)}{\mega\pascal}) phenotypes, with high-strength tissue
    predominating in the population. In our cohort, average peak luminal
    stresses remained below the overall population failure threshold.
    Nevertheless, because an absolute margin of safety depends on the
    co-localization of local stress with local material strength, an unruptured
    remnant composed of degenerate, \enquote{low-strength} tissue
    (\SI{0.68}{\mega\pascal}) could operate much closer to mechanical failure
    than a structurally intact remnant bearing higher absolute stresses. This
    material disparity underscores why peak intramural stress alone cannot
    dictate rupture likelihood; rather, clinical vulnerability reflects the
    interplay between clip-induced stress concentrations and patient-specific
    mural degradation.

    This strength-stress balance is illustrated by our pre- and post-clipping
    case study (case \gls{case5}). Following micro-clipping, the localized peak
    principal stress along the clip contour rose sharply to
    \SI{1.01}{\mega\pascal} --- a \SI{150}{\percent} increase relative to its
    unruptured, pre-clipping baseline. Notably, \SI{1.01}{\mega\pascal}
    substantially exceeds the mean failure threshold reported for
    \enquote{low-strength} aneurysm walls and approaches the lower range of
    \enquote{high-strength} tissue identified by \citet{Robertson2015}. While
    case \gls{case5} represents a stable, unruptured remnant in a high-strength
    wall, this dramatic post-clipping elevation demonstrates that surgical
    closure can induce stress magnitudes capable of exceeding the mechanical
    strength of degenerated arterial tissue. Whether this translates to
    post-operative remnant growth or rupture in patients with compromised wall
    integrity remains a subject of further evaluation.

    The present study extends prior computational studies, which have examined
    changes in WSS and flow distribution around the residual neck in single
    cases or small series \citep{Ogilvy2024,Valencia2013,Satoh2024}. To our
    knowledge, this is the first case series to characterize regional and
    principal stress in both the luminal and external surfaces of residual
    clipped aneurysms and explore differences between aneurysms at bifurcation
    (\gls{mca}) and sidewall locations (\gls{ica}). Computational modeling may
    complement conventional morphological and clinical data during surveillance
    by identifying remnants with concentrated inflow and potentially
    unfavorable wall loading.

\subsection*{Limitations}

    As only six cases were analyzed and pre-clipping images were available for
    only one case, selection bias cannot be excluded, and population-level
    inferences cannot be established. The lack of follow-up radiographic data
    also prevents distinguishing stable from progressive remnants or
    establishing associations with growth, recurrence, or rupture. The
    \gls{tawss} variability within the small sample size limits the reported
    averages to exploratory descriptive estimates. The findings are also
    conditioned by modeling assumptions which were assigned from population
    data, rather than patient-specific flow data, heterogeneous wall thickness,
    and clip-associated stiffening approximated by increasing the Yeoh constant
    rather than modeling direct clip-tissue contact. Because wall properties
    were partly assigned based on \gls{tawss} and \gls{osi}, the solid-stress
    estimates also depend on the assumed relationship between hemodynamics and
    tissue properties. One-way coupling excludes feedback of wall deformation
    on flow, while non-patient-specific boundary conditions may affect stress
    magnitude and distribution. These assumptions warrant sensitivity analysis,
    and without serial imaging, histologic validation, or patient-specific
    wall-strength measurements, the modeled stress fields cannot be translated
    into probabilities of remnant growth or rupture. Nevertheless, the findings
    suggest that clip-adjacent mechanics may provide information beyond remnant
    size alone.

\section{Conclusions}

    This patient-specific one-way \gls{fsi} identified the clip-adjacent wall of
    residual aneurysms as a recurrent focus of abnormal mechanical loading.
    \gls{tawss} was maximal along the clip edge, \gls{osi} levels were elevated
    in the residual sac and the clip zone, while the maximal principal Cauchy
    stress level was localized at the clip attachment patch. Such observations
    suggest that persistent inflow into the residual aneurysm sac, combined
    with the rigidity of the clip, may result in stress concentration along the
    treated wall. Longitudinal studies incorporating patient-specific flow,
    refined clip-wall contact modeling, and serial outcomes are needed to
    determine whether these features distinguish stable from progressive
    remnants.

%% file: tex/supplementaryMaterial.tex
\section*{Supplementary Digital Content 1}
\label{sec:supplementaryDigitalContent}

\subsection*{Fluid-solid Interaction Modeling and Computational Simulations}

    For the simulations of the clipped aneurysms cases, we employed the
    so-called \gls{1wfsi} strategy to numerically solve for the interaction
    between the blood flow and the solid wall motion \citep{Hirschhorn2020}. By
    using this technique, the pulsatile fluid flow is solved by assuming a
    rigid interface, i.e. with zero mass flux, zero pressure gradient, and the
    no-slip condition. Then, at each instant along the cardiac cycle, the
    traction on this interface due to the blood flow is transferred to the
    solid interface counterpart and applied as a traction boundary condition.
    The resulting solid deformation is not transferred back to the fluid
    domain. This model has been previously applied by our group to simulate the
    flow in intracranial aneurysms.

    In the flow solution, blood was assumed as an incompressible Newtonian
    fluid flowing in an isothermal laminar regime. Thus, the flow is governed
    by the continuity and the Navier-Stokes equations:
    \begin{equation} \label{eq:continuityEquation}
        \div{
            \gls{velocity}
        } = 0\,,
    \end{equation}
    \begin{equation} \label{eq:momentumEquation}
        \ddt{
            \left(
                \gls{density}
                \gls{velocity}
            \right)
        }
        +
        \div{
            \left(
                \gls{density}
                \gls{velocity}
                \gls{velocity}
            \right)
        }
        =
        -\grad{\gls{pressure}}
        +
        \gls{dynamicViscosity}
        \laplacian{
            \gls{velocity}
        }\,,
    \end{equation}
    where \gls{velocity} is the flow velocity field, $\gls{density} =
    \SI{1056}{\kilo\gram\per\cubic\meter}$ is the blood density, \gls{pressure}
    is the static pressure, and $\gls{dynamicViscosity} =
    \SI{3.5e-3}{\pascal\second}$ is the dynamic viscosity of the blood.
    Regarding the flow boundary conditions  (see
    \cref{fig:boundaryConditions}), at the flow inlet, a time-varying pulsatile
    velocity profile was imposed, varying spatially according to the
    fully-developed laminar flow in a pipe, thus accounting for the flow
    development at the region of interest. The blood flow rate, corresponding
    to the flow pulse from the beginning of systole until the end of the
    diastole, was obtained by multiplying the normalized flow rate reported by
    \citet{Hoi2010}, for older adults, by the mean blood flow rate in the
    respective aneurysm parent artery reported by \citet{Zarrinkoob2015} (the
    resulting profile is shown in \cref{subfig:flowRateAndPressureProfiles}).
    Additionally, the pressure gradient was set to zero at the inlet. On the
    vascular outlets, a flux-corrected zero-gradient condition was used for the
    velocity and the resistance condition \citep{Chnafa2018}, in which the
    output pressure is proportional to the profile flow time, was used for the
    pressure. It is important to mention that we have employed realistic
    pressure values at the outlets in the fluid-solid model as this is
    essential to provide correct levels of pressure imposed on the walls.

    Regarding the \gls{ia} and artery wall motion, assumed in the
    finite-deformation regime, the momentum equation was solved in the
    total Lagrangian formulation that is written as:
    \begin{equation} \label{eq:momentumEquationTotalLag}
        \gsupsub{density}{solid}{zeroTime}
        \dsdts{\gls{solidDisplacement}}
        =
        \mdiv{
            \left[
                \gls{Jacobian}
                \inv{\gls{deformationGradient}}
                \dprod
                \left(
                    \gsuper{CauchyStress}{solid}
                    +
                    \gsupsub{CauchyStress}{solid}{zeroTime}
                \right)
            \right]
        }\,,
    \end{equation}
    %
    where \gls{solidDisplacement} is the wall displacement,
    \gsupsub{density}{solid}{zeroTime} is the tissue density at the reference
    configuration, and $\gls{deformationGradient} = \gls{identityTensor} +
    \trans{\left(\mgrad{\gls{solidDisplacement}}\right)}$ is the deformation
    gradient and $\gls{Jacobian} = \det{(\gls{deformationGradient})}$. In the
    solid properties, the subscript \enquote{\gls{zeroTime}} indicates any
    property or derivative taken with respect to the reference configuration,
    assumed to be the domain configuration at the start of the cardiac cycle.
    The prestress tensor, \gsupsub{CauchyStress}{solid}{zeroTime}, was computed
    prior to solving each FSI simulation using the same approach employed by
    \citet{Bazilevs2010}.

    The wall tissue was assumed as isotropic and constitutively represented
    by the hyperelastic Yeoh law by using the pseudoelastic modeling approach
    \citep{Fung1993} on the regions of healthy arterias as also on the clipped
    regions. Hence, the Cauchy stress of the wall tissue,
    \gsuper{CauchyStress}{solid}, is given by its strain-energy function,
    \gls{strainEnergyFunction}, as follows:
        \begin{equation} \label{eq:YeohIsochoric}
            \gls{strainEnergyFunction}
            \functionOf{
                \invariant{1}{}
            }
            =
            \materialcoeff{MooneyCoeffs}{1}{0}
            \left(
                \invariant{1}{} - 3
            \right)
            +
            \materialcoeff{MooneyCoeffs}{2}{0}
            \left(
                \invariant{1}{} - 3
            \right)^2\,,
        \end{equation}
    where \invariant{1}{} is the first invariant of the right Cauchy-Green
    deformation tensor. The detailed modeling implemented is presented in our
    previous publication \citep{Oliveira2023}. %
    Regarding solid wall boundary conditions, a pressure of \SI{5}{\mmHg},
    corresponding to the intracranial pressure, was imposed on its outer
    surface. On the branch \enquote{sections} that were artificially created
    after the segmentation process, we imposed fixed zero displacements.

\subsection*{Clipped-region Tissue Modeling}

    The wall thickness and the material constants of the Yeoh law of the
    vascular walls were modelled with a globally heterogeneous model over the
    whole vasculature by computing different thicknesses and material constants
    on the branches and the aneurysm sac. First, the thickness of the branches
    was determined based on the established relationship between arterial
    thickness and lumen diameter. Subsequently, the patient-specific uniform
    thickness of the aneurysm sac surface was estimated as a weighted average
    of the surrounding branch thicknesses. We assumed that the elastic
    constants of the Yeoh law, \materialcoeff{MooneyCoeffs}{1}{0} and
    \materialcoeff{MooneyCoeffs}{2}{0}, were uniform across both the branches
    and the aneurysm sac and all aneurysms were assumed as unruptured. Thus,
    based on average experimental data for ruptured and unruptured aneurysms,
    as provided by \citet{Brunel2018}, on the branches
    $\materialcoeff{MooneyCoeffs}{1}{0} = \SI{0.1067}{\mega\pascal}$ and
    $\materialcoeff{MooneyCoeffs}{2}{0} = \SI{5.1602}{\mega\pascal}$, whereas
    on the aneurysm surface $\materialcoeff{MooneyCoeffs}{1}{0} =
    \SI{0.12}{\mega\pascal}$ and $\materialcoeff{MooneyCoeffs}{2}{0} =
    \SI{6.8}{\mega\pascal}$. Finally, the thickness and elastic constant fields
    of the aneurysm sac were modified to reflect the influence of underlying
    abnormal hemodynamics, specifically characterized by the \gls{tawss} and
    the \gls{osi}, as detailed in our previous publication
    \citet{Oliveira2022}.

    Subsequently, the elastic constants in the vascular surface regions
    identified as being attached to a clip (see \cref{fig:rt2Geometries}) were
    doubled to generate a locally stiffer region representing the clip’s
    presence. \cref{fig:wallTissueModel}a, \ref{fig:wallTissueModel}b, and
    \ref{fig:wallTissueModel}c show the resulting field of
    \materialcoeff{MooneyCoeffs}{2}{0} for three of the cases. The elastic
    constant variation was designed to vary linearly with the distance from the
    contour where the clip was attached to the vessel surface, as demonstrated
    for case \gls{case7} and the plot in \cref{fig:wallTissueModel}c.
    Consequently, the resulting field increases linearly from the aneurysmal
    value of \materialcoeff{MooneyCoeffs}{2}{0} (\SI{6.8}{\mega\pascal}) to
    double that value (see the plot in \cref{fig:wallTissueModel}). This linear
    variation of the elastic constants was modeled based on the clip's
    interaction with the vessel wall, as it does not exert a uniform force
    across its placement location. Rather, its force is concentrated at the
    center of the application region. Finally, consistent with the unruptured
    status of all aneurysms, they exhibit greater stiffness than the
    surrounding arteries. Furthermore, \materialcoeff{MooneyCoeffs}{2}{0} is
    significantly elevated in the vessel regions where clips are attached. The
    material constant \materialcoeff{MooneyCoeffs}{2}{0} primarily governs the
    stiffness of the Yeoh model, thus justifying its selection for modification
    to achieve localized stiffer regions.